%% file: main.tex
\documentclass{jpsj3}
\input{preamble}

\title{Bayesian Estimation of Band-Dispersion Parameters from Angle-Resolved Photoemission Spectroscopy Data}
\author{Hiraku Ishii$^{1}$, Kohei Yamagami$^{2}$, and Masato Okada$^{1,3*}$}
\inst{$^{1}$ Graduate School of Science, The University of Tokyo, Bunkyo, Tokyo 113-0033, Japan\\
  $^{2}$ Japan Synchrotron Radiation Research Institute (JASRI), Sayo, Hyogo 679-5198, Japan\\
  $^{3}$ Graduate School of Frontier Sciences, The University of Tokyo, Kashiwa, Chiba 277-8561, Japan\\}
\date{}

\abst{
  Angle-resolved photoemission spectroscopy (ARPES) probes electronic states.
  Conventional two-stage analysis estimates peak positions by fitting individual spectra then fits a band-dispersion model; thus, peak-position uncertainties may not be fully propagated, and information in the spectrum may not be fully used.
  We applied Bayesian measurement to synthetic ARPES data generated using a cosine-band model and the periodic Anderson model (PAM) and compared two-stage estimation with Bayesian hierarchical modeling.
  The hierarchical approach integrates the spectral-intensity and band-dispersion models and simultaneously estimates parameters from the full two-dimensional photoelectron-count dataset.
  We compared posterior modes, widths, and parameter correlations while varying the Lorentzian HWHM $g$.
  Under most conditions, hierarchical modeling yielded posterior distributions more concentrated around the true values than two-stage estimation.
  For the PAM, Bayesian hierarchical modeling retained the correlation between the hybridization parameter and renormalization factor even at $g=0.1$, whereas two-stage estimation did not.
  At larger $g$, parameter-estimation reliability decreased, with parameter-dependent practical limits.
}
\begin{document}
\maketitle

\input{sections/intro}
\input{sections/formulation_framework}
\FloatBarrier
\input{sections/result}

\clearpage
\input{sections/discussion_conclusion}

\begin{acknowledgment}
This work was supported by JSPS KAKENHI Grant-in-Aid for Scientific Research (A), Japan (JP23H00486),
Data Creation and Utilization-Type Material Research and Development Project, Japan by the Ministry of Education,
Culture, Sports, Science, and Technology (MEXT) (JPMXP1122712807).
\end{acknowledgment}

\noindent $^*$Corresponding author. E-mail: okada@edu.k.u-tokyo.ac.jp\par

\bibliographystyle{jpsj}
\bibliography{arpes_PAM_bayes}

\end{document}

%% file: preamble.tex
\usepackage{amsmath,amssymb,mathtools}
\usepackage{bm}

\usepackage{graphicx}
\usepackage{xcolor}
\usepackage{placeins}
\graphicspath{{figures/}}

\usepackage{array}
\usepackage{booktabs}
\usepackage{multirow}

\usepackage{physics2}

\newif\ifshowcitekey
\showcitekeyfalse

\newcommand{\tempcite}[1]{%
  \ifshowcitekey
    \nocite{#1}%
    {\color{blue}\texttt{[\detokenize{#1}]}}%
  \else
    \cite{#1}%
  \fi
}


%% file: sections/intro.tex

\section{Introduction}
Angle-resolved photoemission spectroscopy (ARPES) is a powerful experimental technique for directly probing
electronic band dispersion, which relates electron momentum to energy.
In ARPES, a material is irradiated with vacuum-ultraviolet or X-ray photons, and the emission angles and kinetic
energies of the resulting photoelectrons are measured.
\tempcite{zhang_angle-resolved_2022,sobota_angle-resolved_2021}\par

In conventional ARPES data analysis, energy distribution curves (EDCs) or momentum distribution curves are
extracted from a two-dimensional spectrum and fitted individually.
A band-dispersion model is then fitted to the resulting peak positions.
\tempcite{sobota_angle-resolved_2021,nakatani_evidence_2018}
Because the individual spectra are analyzed separately, uncertainties in the estimated peak positions may not be fully
propagated to the subsequent band-dispersion analysis.
Information contained in the full two-dimensional spectrum may also not be fully used.
This limitation makes it difficult to quantitatively assess the uncertainty in the final parameter estimates.
\tempcite{katakami_bayesian_2022}\par

Bayesian measurement has been developed as a framework in which the data-generating process of an
experiment is described by a probabilistic model, enabling physical parameters and their uncertainties to be evaluated
through posterior distributions.
\tempcite{nagata_bayesian_2012,nagata_bayesian_2019}
For spectral data with dispersion relations, methods have been proposed that jointly model the spectral-intensity
generation process and underlying physical model, enabling physical parameters to be estimated directly
from the entire spectrum.
\tempcite{sakamoto_bayesian_2020,katakami_bayesian_2022}
Bayesian methods have also been applied to estimate quasiparticle properties from ARPES spectra.
\tempcite{tokuda_unveiling_2021}\par

The aim of the present study is to apply this framework to ARPES data and compare the performance of two-stage
estimation and Bayesian hierarchical modeling in estimating band-dispersion parameters.
Because the posterior distributions may be multimodal, we use the
replica-exchange Monte Carlo (REMC) method to reduce the risk of Markov chains becoming trapped in local modes.
\tempcite{hukushima_exchange_1996}\par

We generate synthetic ARPES data using the periodic Anderson model (PAM) and a cosine-band model as a
reference, with parameter values based on those reported in ARPES measurements of a heavy $f$-electron system.
\tempcite{nakatani_evidence_2018}
We analyze these data using two methods.
In two-stage estimation, the band-dispersion model is fitted to peak positions obtained by fitting the individual EDCs.
In Bayesian hierarchical modeling, the spectral-intensity and band-dispersion models are integrated, and the entire
two-dimensional photoelectron-count dataset is analyzed directly.\par

We compare the posterior distributions obtained with the two methods in terms of their proximity to the true values,
distribution widths, and correlations between parameters.
We further vary the Lorentzian HWHM $g$ to investigate how peak broadening affects
estimation performance and explore the practical limits of reliable parameter estimation.\par

The remainder of this paper is organized as follows.
Section 2 describes the data-generating process and formulation.
Section 3 presents the setup and results of the numerical experiments.
Section 4 provides the discussion and conclusions.

%% file: sections/formulation_framework.tex

\section{Formulation}
This section describes the data-generating process for the ARPES data considered in this study and 
presents the formulations of two-stage estimation and Bayesian hierarchical modeling.
\subsection{Data-generating process}

We consider the band dispersion based on the PAM, which has been used to analyze
ARPES data for a heavy $f$-electron system, together with a cosine-band model as a reference.
Here, $q$ and $a_{\mathrm{lat}}$ denote the physical wave number and lattice constant, respectively, and we introduce
the dimensionless wave number
\begin{equation}
  k=\frac{q a_{\mathrm{lat}}}{\pi}.
\end{equation}
Under this definition, the first Brillouin zone
$q\in[-\pi/a_{\mathrm{lat}},\pi/a_{\mathrm{lat}}]$ corresponds to $k\in[-1,1]$.
In the numerical calculations, we restrict the range to $k\in[0,\pi/4]$ and use it to generate and analyze
synthetic ARPES data.\par

The photoelectron-count dataset is denoted as
$\bm{D} = \{k_i,E_j,I_{ij}\}_{i=1,\cdots,N_k,j=1,\cdots,N_E}$,
where $k_i$ and $E_j$ denote the dimensionless wave number and binding energy, respectively.
The quantities $N_k$ and $N_E$ denote the numbers of data points along the wave-number and binding-energy axes,
respectively.
Furthermore, $I_{ij}$ is the photoelectron count measured at wave number $k_i$ and binding energy $E_j$.
We use the band-dispersion model used by Nakatani et al.\ in their ARPES analysis of a heavy $f$-electron system.
\tempcite{nakatani_evidence_2018}\par

  \begin{equation}
    E(k_i) = \frac{1}{2}\biggl\{\varepsilon(k_i) + E_0 - \sqrt{(\varepsilon(k_i) - E_0)^2 + 4aV^2}\biggr\},\label{PAM_band}
  \end{equation}
where $E_0$ is the effective $f$-electron level incorporating interactions with the conduction electrons,
$V$ is the hybridization parameter describing the coupling between the conduction and $f$ electrons, and $a$ is
the renormalization factor that reflects the interaction-induced modification of the hybridization.
Furthermore, $\varepsilon(k_i)$ is the conduction-electron band dispersion defined by
  \begin{equation}
    \varepsilon(k_i) = -D\cos(\pi k_i) - \mu\label{free_ele},
  \end{equation}
which corresponds to the cosine-band model.
Here, $D$ and $\mu$ denote the bandwidth and chemical potential, respectively.
Using the PAM band dispersion, the expected photoelectron count at $(k_i,E_j)$ is expressed as
  \begin{equation}
    \lambda(k_i,E_j;\bm{\theta})
    =
    f(E_j;E_F,T)\cdot\frac{A}{\pi}
    \frac{g}{(E_j - E_F - E(k_i))^2 + g^2},
    \label{arpes_spectral}
  \end{equation}
where $\bm{\theta}$ denotes the set of parameters to be inferred in the expected-count model.
The quantities $A$ and $E_F$ denote the amplitude parameter and Fermi level, respectively.
The function $f(E_j;E_F,T)$ denotes the Fermi--Dirac distribution function, where $T$ is the temperature.
$T$ was fixed at $8\,\mathrm{K}$ throughout the numerical calculations.\par
We treat the ARPES measurements as photoelectron count data and, following previous Bayesian modeling of count data,
\tempcite{nagata_bayesian_2019,katakami_bayesian_2022}
assume that the count at each observation point follows a Poisson distribution.
The data-generating process is therefore formulated as
  \begin{equation}
    I_{ij}
    \mid k_i,E_j,\bm{\theta}
    \sim
    \mathrm{Poisson}
    \left(
      \lambda(k_i,E_j;\bm{\theta})
    \right),
    \label{eq:poisson_generation}
  \end{equation}
where the counts at different observation points are assumed conditionally independent 
given $\bm{\theta}$ and observation coordinates $(k_i,E_j)$.\par

\begin{figure}[htbp]
  \centering
  \begin{minipage}[t]{0.48\textwidth}
    \centering
    \includegraphics[width=\linewidth]{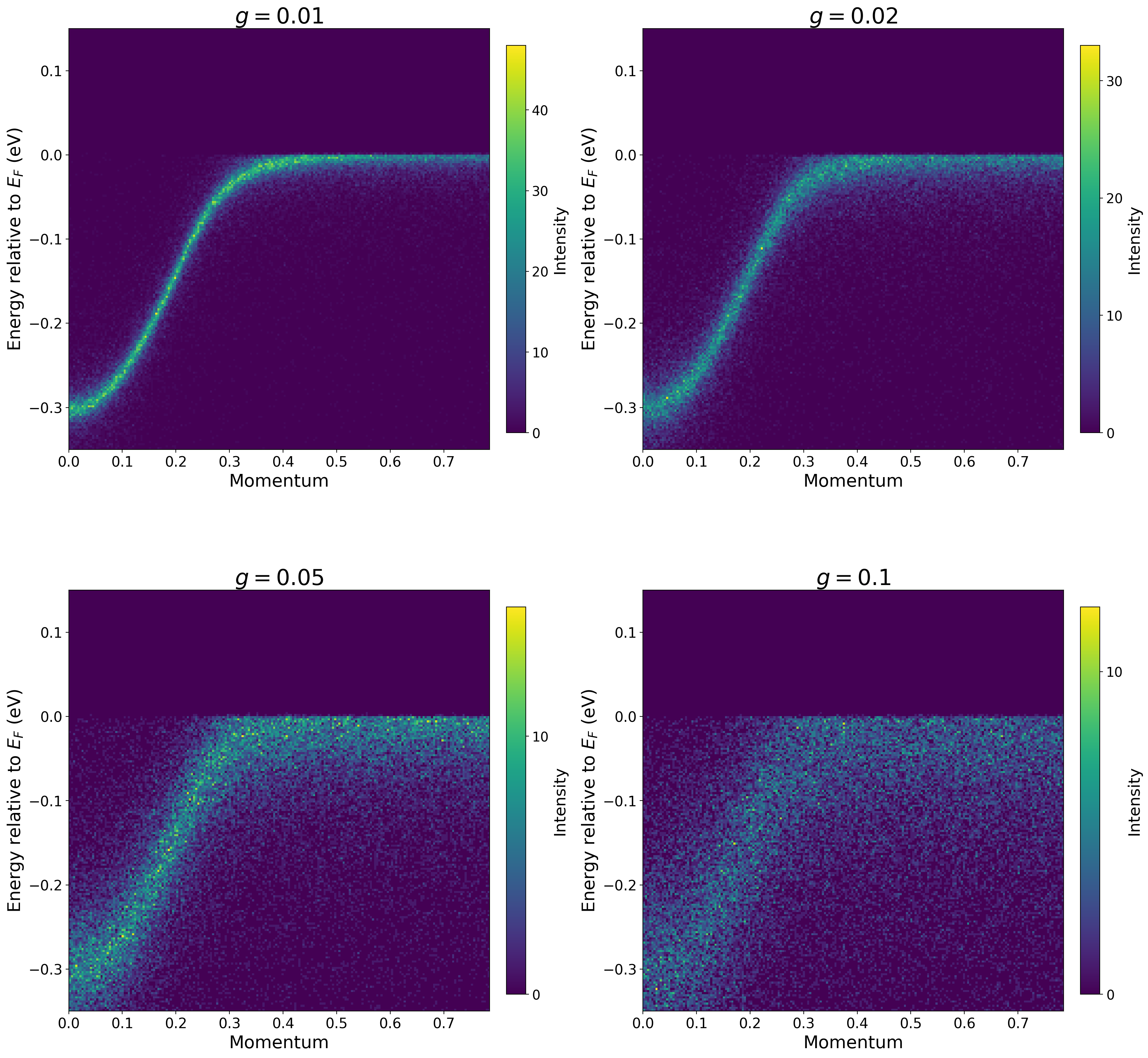}
    \par\small (a) Two-stage estimation
  \end{minipage}\hfill
  \begin{minipage}[t]{0.48\textwidth}
    \centering
    \includegraphics[width=\linewidth]{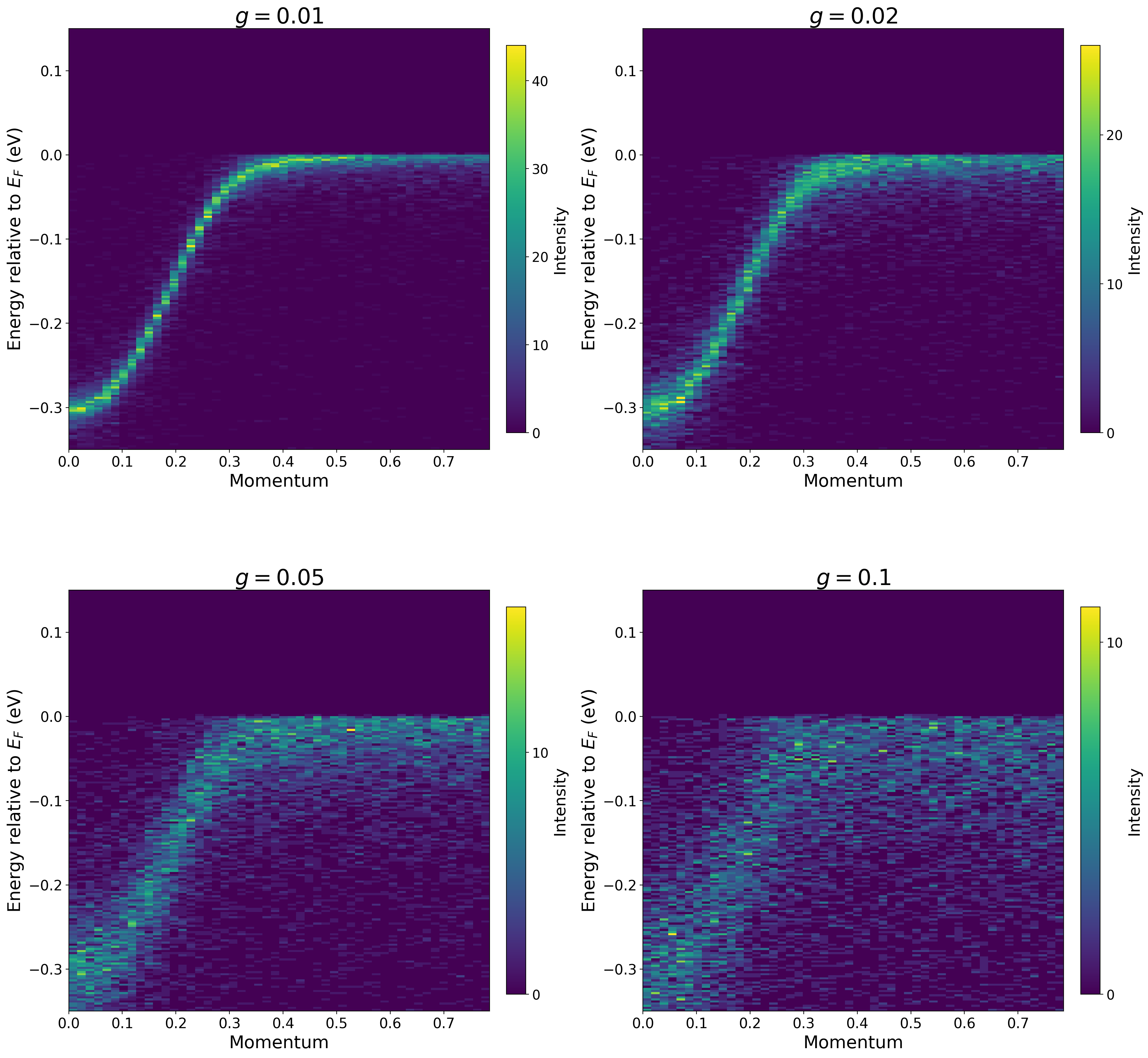}
    \par\small (b) Bayesian hierarchical modeling
  \end{minipage}
  \caption{(Color online) Synthetic ARPES data generated for $g=0.01,0.02,0.05,0.1$.
  Panels (a) and (b) show the data used for two-stage estimation and Bayesian hierarchical modeling, respectively.}
  \label{fig:syn_data_two_stage_all_g}
\end{figure}

\begin{figure}[htbp]
  \centering
  \includegraphics[width=0.48\textwidth]{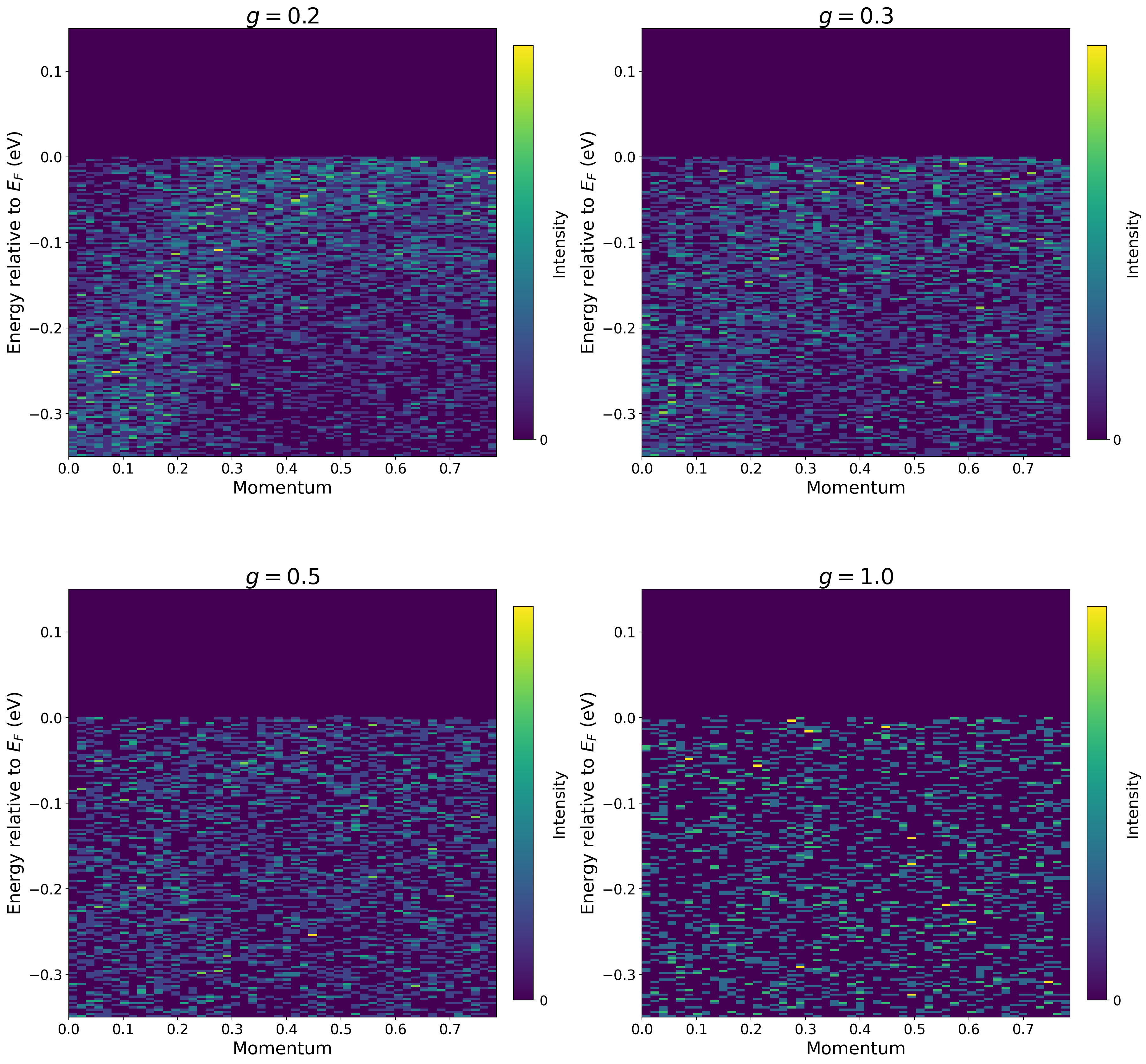}
  \caption{(Color online) Synthetic ARPES data generated for $g=0.2,0.3,0.5,1.0$.
  These data are used to further investigate the practical limits of Bayesian hierarchical modeling.}
  \label{fig:syn_data_hierarchical_g}
\end{figure}

\begin{figure}[htbp]
  \centering
  \begin{minipage}[t]{0.48\textwidth}
    \centering
    \includegraphics[width=\linewidth]{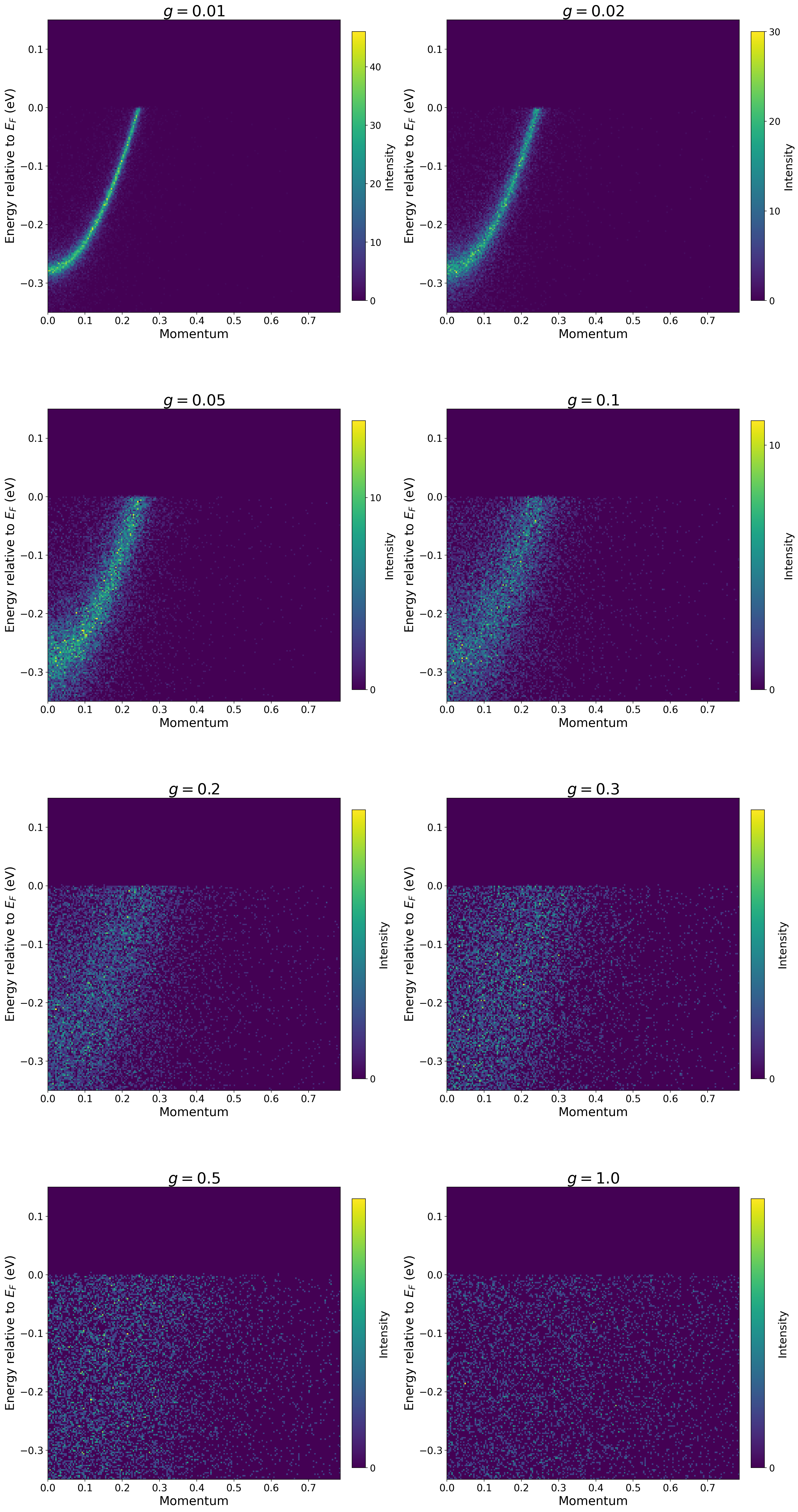}
    \par\small (a) Two-stage estimation
  \end{minipage}\hfill
  \begin{minipage}[t]{0.48\textwidth}
    \centering
    \includegraphics[width=\linewidth]{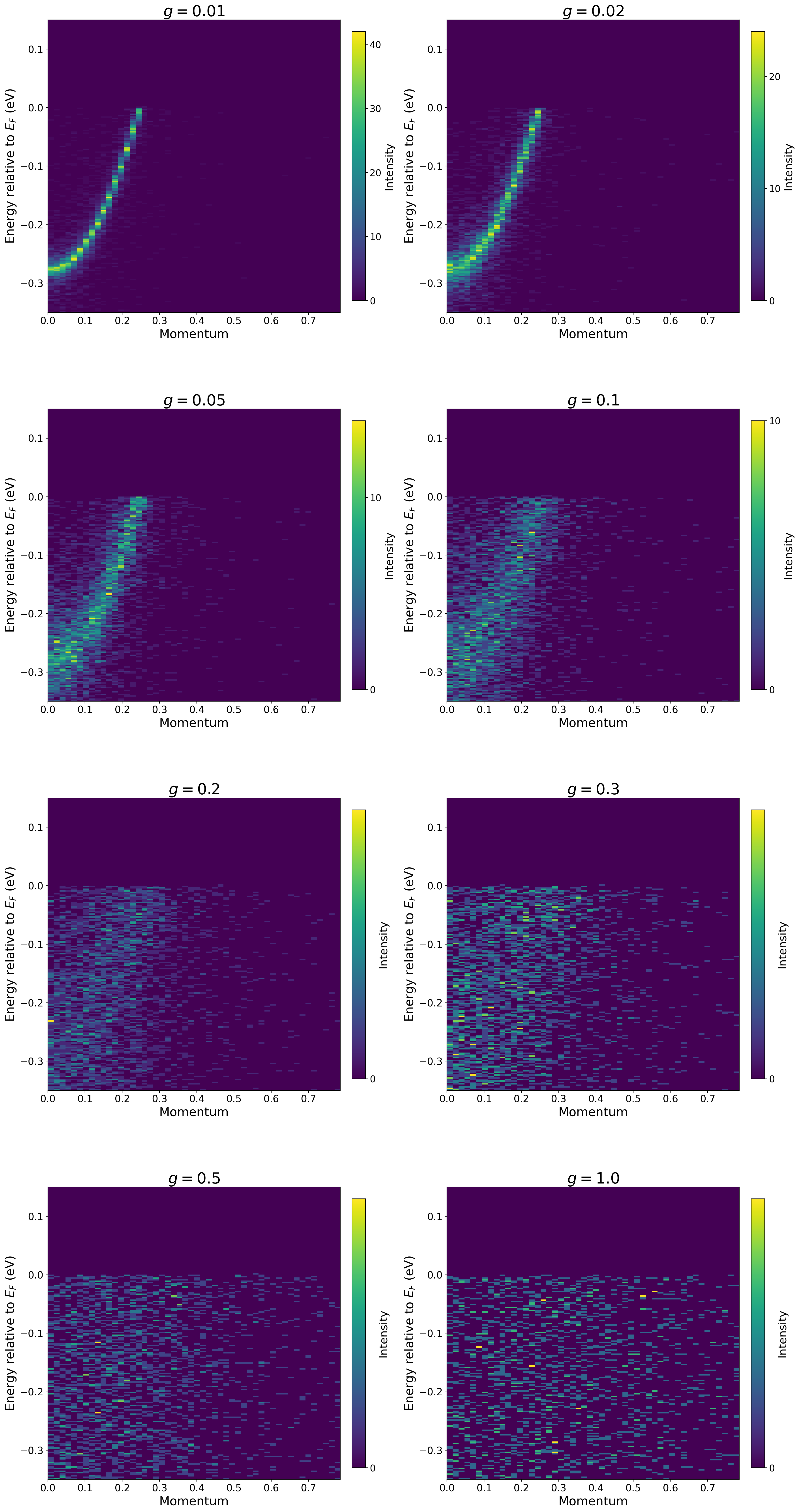}
    \par\small (b) Bayesian hierarchical modeling
  \end{minipage}
  \caption{(Color online) Synthetic ARPES data generated for
  $g=0.01,0.02,0.05,0.1,0.2,0.3,0.5,1.0$.
  Panels (a) and (b) show the data used for two-stage estimation and Bayesian hierarchical modeling, respectively.}
  \label{fig:syn_data}
\end{figure}

The true values of the fixed parameters used to generate the synthetic data are listed in
Table~\ref{tab:true_parameters}.
The PAM band-dispersion parameters $D$, $\mu$, $E_0$, $a$, and $V$ were chosen with reference to the ARPES
analysis by Nakatani et al.
\tempcite{nakatani_evidence_2018}
In contrast, $A$ and $E_F$ were fixed for our numerical experiments.
To examine how peak broadening affects parameter-estimation performance, we varied $g$ over
eight values: $0.01$, $0.02$, $0.05$, $0.1$, $0.2$, $0.3$, $0.5$, and $1.0$.
Synthetic data based on the PAM are shown in
Figs.~\ref{fig:syn_data_two_stage_all_g} and \ref{fig:syn_data_hierarchical_g} by two-stage estimation and Bayesian hierarchical modeling, respectively,
whereas those based on the cosine-band model are shown in Fig.~\ref{fig:syn_data}.
To compare the two methods under the same wave-number conditions, data at 50 wave-number points were used to
estimate the band-dispersion parameters with both methods.
For two-stage estimation, the EDCs corresponding to these 50 wave-number points were extracted from synthetic data
generated at 200 wave-number points.
For Bayesian hierarchical modeling, a separate photoelectron-count dataset was generated at the same 50 wave-number
points.

\begin{table}[t]
\caption{True values of the fixed parameters used to generate the synthetic data.}
\label{tab:true_parameters}
\centering
\begin{tabular}{lcc}
\hline
Parameter
& PAM
& Cosine-band model \\ \hline
$A$   &1.0 & 1.0\\
$E_F$ & 0.0 & 0.0 \\
$D$   & 1.0 & 1.0 \\
$\mu$ & $-0.722$ & $-0.722$ \\
$E_0$ & 0.0111 & -- \\
$a$   & 0.475 & -- \\
$V$   & 0.13 & -- \\ \hline
\end{tabular}
\end{table}

\subsection{Bayesian measurement}
We use the Bayesian measurement framework to estimate the parameters of the physical model from the ARPES data.
Let $\bm{D}$ denote the observed dataset and $\bm{\theta}$ the model parameters to be estimated.
Bayes' theorem gives the posterior distribution of the parameters as
  \begin{equation}
    p(\bm{\theta}|\bm{D}) = \frac{p(\bm{D}|\bm{\theta})p(\bm{\theta})}{p(\bm{D})}, \label{eq:bayes_theorem}
  \end{equation}
where $p(\bm{D}|\bm{\theta})$ is the likelihood function, which represents the probability of observing
$\bm{D}$ given $\bm{\theta}$ and determined by the data-generating process.
The distribution $p(\bm{\theta})$ is the prior distribution representing prior knowledge of the parameters.
The denominator $p(\bm{D})$, called the marginal likelihood or evidence, is defined as
  \begin{equation}
    p(\bm{D}) = \int p(\bm{D}|\bm{\theta})p(\bm{\theta}) d\bm{\theta}.
  \end{equation}
Because $p(\bm{D})$ does not depend on $\bm{\theta}$ and can be treated as a normalization constant in parameter
estimation, the posterior distribution satisfies
  \begin{equation}
    p(\bm{\theta}|\bm{D}) \propto p(\bm{D}|\bm{\theta})p(\bm{\theta}), \label{eq:posterior_prop}
  \end{equation}
thus is proportional to the product of the likelihood and prior distribution.
Sampling from the posterior distribution enables quantitative evaluation of the parameter estimates and their
credible intervals.

\subsection{Physical parameter estimation}
\begin{figure}[htbp]
  \centering
  \includegraphics[scale=0.5]{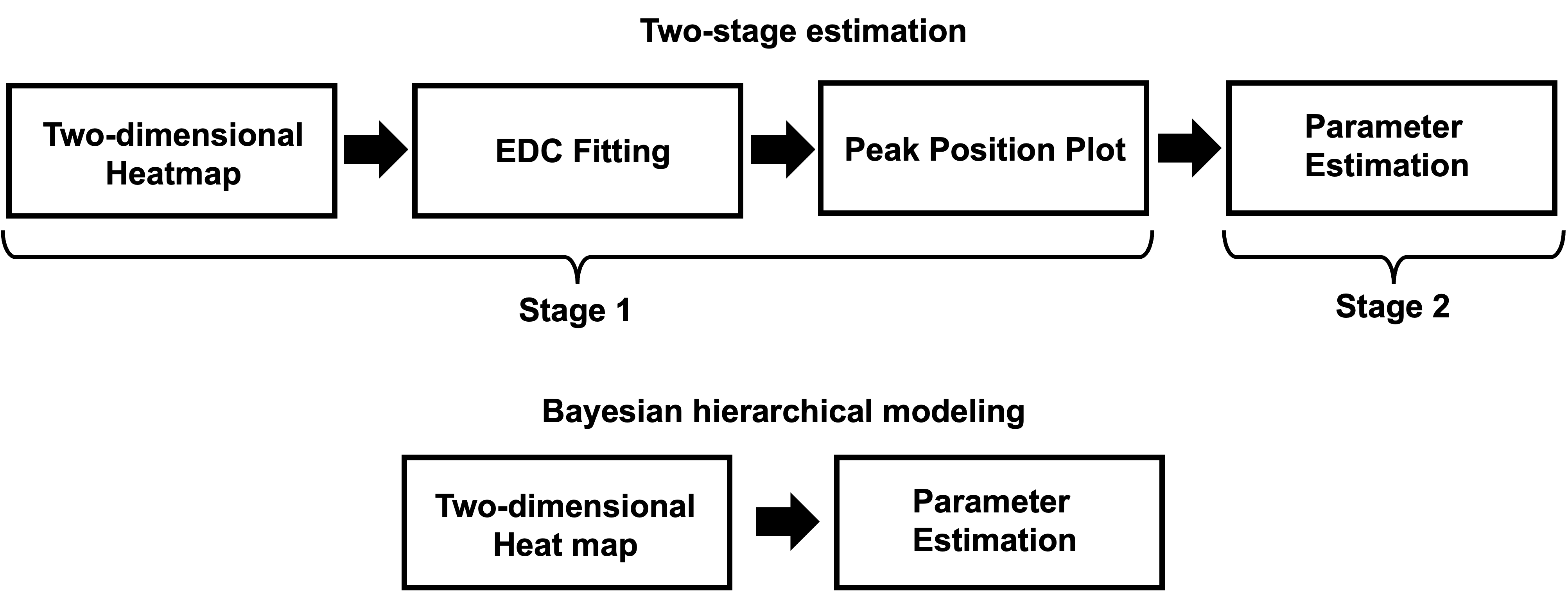}
  \caption{Workflows of two-stage estimation and Bayesian hierarchical modeling.
  Bayesian hierarchical modeling integrates the EDC analysis step of two-stage estimation into a single inference
  procedure.}
  \label{fig:methods}
\end{figure}

Figure~\ref{fig:methods} shows the workflows of two-stage estimation and Bayesian hierarchical modeling.
\subsubsection{Two-stage estimation}
This method analyzes an ARPES intensity map in two stages.
In the first stage, the intensity map is sliced at a fixed wave number to obtain an EDC.
Each EDC is fitted using Bayesian measurement to estimate parameters such as its peak position.
In the second stage, a band-dispersion model is fitted using Bayesian measurement to the peak positions estimated in
the first stage.
This procedure provides estimates and credible intervals for the band-dispersion parameters.\par

We formulate two-stage estimation based on Bayesian measurement.
In the first stage, the dataset for an EDC is written as
\[
  \bm{D}_{\mathrm{first}}
  =
  \{E_i,I_i\}_{i=1,\ldots,N_E}.
\]
This dataset is described with the model
  \begin{equation}
    I_{\mathrm{first}}(E_i;\bm{\theta}_{\mathrm{first}}) = f(E_i;E_F,T)\cdot\frac{A}{\pi}\frac{g}{(E_i - E_F - E_{\mathrm{peak}})^2 + g^2},\label{model_first}
  \end{equation}
where $f(E_i;E_F,T)$ is the Fermi--Dirac distribution function, and the model parameters to be estimated are
$\bm{\theta}_{\mathrm{first}} = \{g,A,E_{\mathrm{peak}},E_F\}$.
The observed photoelectron count $I_i$ is assumed to follow a Poisson distribution with mean
$I_{\mathrm{first}}(E_i;\bm{\theta}_{\mathrm{first}})$.
Thus, its conditional probability at binding energy $E_i$ is given by
  \begin{equation}
    p(I_i|E_i,\bm{\theta}_{\mathrm{first}}) = \frac{I_{\mathrm{first}}(E_i;\bm{\theta}_{\mathrm{first}})^{I_i}\exp(-I_{\mathrm{first}}(E_i;\bm{\theta}_{\mathrm{first}}))}{I_i!}.\label{first_noise_poisson}
  \end{equation}
With Eq.~\eqref{first_noise_poisson}, the observed counts
$\{I_i\}_{i=1}^{N_E}$ are assumed to be conditionally independent given the energy points
$\{E_i\}_{i=1}^{N_E}$ and parameters $\bm{\theta}_{\mathrm{first}}$.
The likelihood of the dataset $\bm{D}_{\mathrm{first}}$ is therefore
  \begin{equation}
    \begin{split}
      p(\bm{D}_{\mathrm{first}}|\bm{\theta}_{\mathrm{first}}) &= \prod_{i=1}^{N_E} p(I_i|E_i,\bm{\theta}_{\mathrm{first}})\\
      &= \exp(-N_E\mathcal{E}(\bm{\theta}_{\mathrm{first}})),\label{likeli_first}
    \end{split}
  \end{equation}
where $\mathcal{E}(\bm{\theta}_{\mathrm{first}})$ is defined as
  \begin{equation}
    \mathcal{E}(\bm{\theta}_{\mathrm{first}}) \coloneqq \frac{1}{N_E}\sum^{N_E}_{i=1}\biggl\{I_{\mathrm{first}}(E_i;\bm{\theta}_{\mathrm{first}}) - I_i\log{I_{\mathrm{first}}(E_i;\bm{\theta}_{\mathrm{first}})} + \sum^{I_i}_{n=1}\log{n}\biggr\}.\label{error_first}
  \end{equation}
Using Bayes' theorem, the posterior distribution of $\bm{\theta}_{\mathrm{first}}$ is
  \begin{equation}
    \begin{split}
      p(\bm{\theta}_{\mathrm{first}}|\bm{D}_{\mathrm{first}}) &= \frac{p(\bm{D}_{\mathrm{first}}|\bm{\theta}_{\mathrm{first}})p(\bm{\theta}_{\mathrm{first}})}{p(\bm{D}_{\mathrm{first}})}\\
      & \propto \exp(-N_E\mathcal{E}(\bm{\theta}_{\mathrm{first}}))p(\bm{\theta}_{\mathrm{first}}).\label{posterior_first}
    \end{split}
  \end{equation}
\par
We next formulate the second stage.
The spectral peak positions $E_{\mathrm{peak}}$ estimated in the first stage are treated as observed data.
The dataset is
$\bm{D}_{\mathrm{second}} = \{k_i,E_{{\mathrm{peak}},i}\}_{i=1,\cdots,N_k}$ and described using the PAM band dispersion
  \begin{equation}
    E(k_i;\bm{\theta}_{\mathrm{second}}) = \frac{1}{2}\biggl\{\varepsilon(k_i) + E_0 - \sqrt{(\varepsilon(k_i) - E_0)^2 + 4aV^2}\biggr\},\label{PAM_second}
  \end{equation}
where $\varepsilon(k_i)=-D\cos(\pi k_i)-\mu$.
For the PAM, the model parameters to be estimated are
$\bm{\theta}_{\mathrm{second}}=\{a,V,E_0,D,\mu\}$.
For the cosine-band model, we instead use
$E(k_i;\bm{\theta}_{\mathrm{second}})
=\varepsilon(k_i)=-D\cos(\pi k_i)-\mu$
with $\bm{\theta}_{\mathrm{second}}=\{D,\mu\}$.
We assume that the observed binding energy $E_{\mathrm{peak},i}$ at $k_i$ is obtained by adding
Gaussian noise to the true band dispersion.
Specifically, at each wave-number point, we introduce a Gaussian random variable $\epsilon_i$ with mean zero and
variance $\sigma^2$ and assume
  \begin{equation}
    E_{{\mathrm{peak},i}} = E(k_i;\bm{\theta}_{\mathrm{second}}) + \epsilon_i.\label{gauss_noise_second}
  \end{equation}
The $\sigma^2$ can be estimated together with $\bm{\theta}_{\mathrm{second}}$ using Bayesian measurement.
For convenience in the implementation, we introduce the precision parameter $b\coloneqq1/\sigma^2$ and estimate
$b$ instead of $\sigma^2$.
From Eq.~\eqref{gauss_noise_second}, the conditional probability density of
$E_{\mathrm{peak},i}$ at $k_i$ is expressed as 
\begin{equation}
  p(E_{\mathrm{peak},i}
  \mid k_i,\bm{\theta}_{\mathrm{second}},b)
  =
  \left(\frac{b}{2\pi}\right)^{\frac{1}{2}}
  \exp\left[
    -\frac{b}{2}
    \left\{
      E_{\mathrm{peak},i}
      -E(k_i;\bm{\theta}_{\mathrm{second}})
    \right\}^{2}
  \right].
  \label{gauss_noise_joint}
\end{equation}

The observations $\{E_{\mathrm{peak},i}\}_{i=1}^{N_k}$ are assumed conditionally independent given the
wave-number points $\{k_i\}_{i=1}^{N_k}$, parameter set $\bm{\theta}_{\mathrm{second}}$, and $b$.
The likelihood of $\bm{D}_{\mathrm{second}}$ for $\bm{\theta}_{\mathrm{second}}$ and $b$ is therefore
\begin{equation}
  \begin{aligned}
    p(\bm{D}_{\mathrm{second}}
    \mid\bm{\theta}_{\mathrm{second}},b)
    &=
    \prod_{i=1}^{N_k}
    p(E_{\mathrm{peak},i}
    \mid k_i,\bm{\theta}_{\mathrm{second}},b)
    \\
    &=
    \exp\left[
      -N_k
      \mathcal{E}(\bm{\theta}_{\mathrm{second}},b)
    \right],
  \end{aligned}
\end{equation}
where $\mathcal{E}(\bm{\theta}_{\mathrm{second}},b)$ is defined as
  \begin{equation}
    \mathcal{E}(\bm{\theta}_{\mathrm{second}},b) \coloneqq -\frac{1}{2}\log\biggl(\frac{b}{2\pi}\biggr) + \frac{b}{2N_k}\sum^{N_k}_{i=1}(E_{{\mathrm{peak},i}} - E(k_i;\bm{\theta}_{\mathrm{second}}))^2.
  \end{equation}
Using Bayes' theorem, the posterior distribution of $\bm{\theta}_{\mathrm{second}}$ and $b$ is
  \begin{equation}
    \begin{split}
      p(\bm{\theta}_{\mathrm{second}},b|\bm{D}_{\mathrm{second}}) &= \frac{p(\bm{D}_{\mathrm{second}}|\bm{\theta}_{\mathrm{second}},b)p(\bm{\theta}_{\mathrm{second}},b)}{p(\bm{D}_{\mathrm{second}})}\\
      & \propto \exp(-N_k\mathcal{E}(\bm{\theta}_{\mathrm{second}},b))p(\bm{\theta}_{\mathrm{second}},b).\label{posterior_second}
    \end{split}
  \end{equation}
Based on Eqs.~\eqref{posterior_first} and \eqref{posterior_second}, we sample the posterior distributions of the parameters using the REMC method.
\tempcite{hukushima_exchange_1996}
The resulting samples are used to quantitatively evaluate the parameter estimates and their credible intervals.

\subsubsection{Bayesian hierarchical modeling}
Bayesian hierarchical modeling integrates the first and second stages of two-stage estimation.
With this method, the dataset consists of photoelectron counts measured at different wave-number and binding-energy
points and is written as
\[
  \bm{D}_{\mathrm{hie}}
  =
  \{k_i,E_j,I_{ij}\}_{i=1,\ldots,N_k;\,j=1,\ldots,N_E}.
\]
This dataset is described with the model
  \begin{equation}
    I(k_i,E_j;\bm{\theta}_\mathrm{hie}) = f(E_j;E_F,T)\cdot\frac{A}{\pi}\frac{g}{(E_j - E_F - E(k_i;\bm{\theta}_{\mathrm{hie}}))^2 + g^2},
  \end{equation}
where $E(k_i;\bm{\theta}_{\mathrm{hie}})$ is the PAM band dispersion defined by
Eq.~\eqref{PAM_second}.
For the PAM, the parameters of the integrated model to be estimated are
$\bm{\theta}_{\mathrm{hie}}=\{g,A,E_F,a,V,E_0,D,\mu\}$.
For the cosine-band model, $E(k_i;\bm{\theta}_{\mathrm{hie}})$ is replaced with
$\varepsilon(k_i)=-D\cos(\pi k_i)-\mu$, and the parameter set is
$\bm{\theta}_{\mathrm{hie}}=\{g,A,E_F,D,\mu\}$.
As in the first stage of two-stage estimation, we assume that $I_{ij}$ follows a Poisson distribution with mean
$I(k_i,E_j;\bm{\theta}_{\mathrm{hie}})$.
Its conditional probability is therefore given by
  \begin{equation}
    p(I_{ij}|k_i,E_j,\bm{\theta}_\mathrm{hie}) = \frac{I(k_i,E_j;\bm{\theta}_{\mathrm{hie}})^{I_{ij}}\exp(-I(k_i,E_j;\bm{\theta}_{\mathrm{hie}}))}{I_{ij}!}.
  \end{equation}
The counts $\{I_{ij}\}$ at different wave-number and binding-energy points are assumed conditionally
independent given the observation coordinates $\{k_i,E_j\}$ and parameters $\bm{\theta}_{\mathrm{hie}}$.
The likelihood of $\bm{D}_{\mathrm{hie}}$ for $\bm{\theta}_{\mathrm{hie}}$ is therefore
  \begin{equation}
    \begin{split}
      p(\bm{D}_{\mathrm{hie}}|\bm{\theta}_{\mathrm{hie}}) &= \prod^{N_k}_{i=1}\prod^{N_E}_{j=1}p(I_{ij}|k_i,E_j,\bm{\theta}_\mathrm{hie})\\
      &= \exp(-N_kN_E \mathcal{E}(\bm{\theta}_{\mathrm{hie}})),
    \end{split}
  \end{equation}
where $\mathcal{E}(\bm{\theta}_{\mathrm{hie}})$ is defined as
  \begin{equation}
    \mathcal{E}(\bm{\theta}_{\mathrm{hie}}) \coloneqq \frac{1}{N_kN_E}\sum^{N_k}_{i=1}\sum^{N_E}_{j=1}\biggl\{I(k_i,E_j;\bm{\theta}_{\mathrm{hie}}) - I_{ij}\log{I(k_i,E_j;\bm{\theta}_\mathrm{hie})} + \sum^{I_{ij}}_{n=1}\log{n}\biggr\}.
  \end{equation}
Using Bayes' theorem, the posterior distribution of $\bm{\theta}_{\mathrm{hie}}$ is
  \begin{equation}
    \begin{split}
      p(\bm{\theta}_{\mathrm{hie}}|\bm{D}_{\mathrm{hie}}) &= \frac{p(\bm{D}_{\mathrm{hie}}|\bm{\theta}_{\mathrm{hie}})p(\bm{\theta}_{\mathrm{hie}})}{p(\bm{D}_{\mathrm{hie}})}\\
      & \propto \exp(-N_kN_E\mathcal{E}(\bm{\theta}_{\mathrm{hie}}))p(\bm{\theta}_{\mathrm{hie}}).\label{posterior_hie}
    \end{split}
  \end{equation}
We sample the posterior distribution of each parameter using the REMC method based on
Eq.~\eqref{posterior_hie}.
The resulting samples are used to determine the parameter estimates and their credible intervals.\par

The prior distributions used for Bayesian measurement of the PAM and cosine-band models are summarized
in Tables~\ref{tab:priors_PAM} and \ref{tab:priors_free_ele}, respectively,
where $p(x)=\text{Uniform}(x;\ell,u)$ denotes the uniform distribution on $[\ell,u]$, whereas
$p(x)=\text{Normal}(x;m,\sigma)$ denotes the normal distribution with mean $m$ and standard deviation $\sigma$.

\begin{table}[t]
\caption{Prior distributions used with each estimation method for data generated using the PAM.}
\label{tab:priors_PAM}
\centering
\begin{tabular}{lll}
\hline
Parameter & Estimation method & Prior distribution \\ \hline
$g$ & Both methods & $p(g) = \text{Uniform}(g; 0.0, 2.0)$ \\
$A$ & Both methods & $p(A) = \text{Uniform}(A; 0.0, 2.0)$ \\
$E_{\mathrm{peak}}$ & Two-stage estimation (first stage) & $p(E_{\mathrm{peak}}) = \text{Uniform}(E_{\mathrm{peak}}; -1.0, 0.5)$ \\
$E_F$ & Two-stage estimation (first stage) & $p(E_F) = \text{Normal}(E_F; 0.0, 0.025)$ \\
& Bayesian hierarchical modeling & $p(E_F) = \text{Uniform}(E_F; -1.5, 1.5)$ \\
$D$ & Both methods & $p(D) = \text{Uniform}(D; 0.5, 5.5)$ \\
$V$ & Both methods & $p(V) = \text{Uniform}(V; 0.0, 0.5)$ \\
$\mu$ & Both methods & $p(\mu) = \text{Uniform}(\mu; -3.0, -0.5)$ \\
$E_0$ & Both methods & $p(E_0) = \text{Uniform}(E_0; -0.5, 0.5)$ \\
$a$ & Both methods & $p(a) = \text{Uniform}(a; 0.0, 1.0)$ \\
$b$ & Two-stage estimation (second stage) & $p(b) = \text{Uniform}(b; 0.0, 50000)$ \\ \hline
\end{tabular}
\end{table}

\begin{table}[t]
\caption{Prior distributions used with each estimation method for data generated from the cosine-band model.}
\label{tab:priors_free_ele}
\centering
\begin{tabular}{lll}
\hline
Parameter & Estimation method & Prior distribution \\ \hline
$g$ & Both methods & $p(g) = \text{Uniform}(g; 0.0, 2.0)$ \\
$A$ & Both methods & $p(A) = \text{Uniform}(A; 0.0, 2.0)$ \\
$E_{\mathrm{peak}}$ & Two-stage estimation (first stage) & $p(E_{\mathrm{peak}}) = \text{Uniform}(E_{\mathrm{peak}}; -1.0, 0.5)$ \\
$E_F$ & Two-stage estimation (first stage) & $p(E_F) = \text{Normal}(E_F; 0.0, 0.025)$ \\
& Bayesian hierarchical modeling & $p(E_F) = \text{Uniform}(E_F; -1.5, 1.5)$ \\
$D$ & Both methods & $p(D) = \text{Uniform}(D; 0.5, 5.5)$ \\
$\mu$ & Both methods & $p(\mu) = \text{Uniform}(\mu; -3.0, -0.5)$ \\
$b$ & Two-stage estimation (second stage) & $p(b) = \text{Uniform}(b; 0.0, 50000)$ \\ \hline
\end{tabular}
\end{table}

%% file: sections/result.tex

\section{Results}
\label{sec:numerical_experiments}

This section presents the setup and results of numerical experiments using synthetic data.
We conducted numerical experiments using two-stage estimation and Bayesian hierarchical modeling and compared
their performance.
The REMC settings used for the two methods are summarized in
Tables~\ref{tab:remc_settings_2step} and \ref{tab:remc_settings_hie}, respectively.
The same settings were used to analyze data generated from the PAM and cosine-band model.

\begin{table}[htbp]
\caption{REMC settings for two-stage estimation.}
\label{tab:remc_settings_2step}
\centering
\begin{tabular}{lcc}
\hline
Setting & First stage & Second stage \\ \hline
Number of iterations & 20,000 & 100,000 \\
Number of burn-in iterations & 10,000 & 25,000 \\
Number of replicas & 50 & 50 \\
Inverse temperature $\beta_l$ & \multicolumn{2}{c}{$\beta_0=0, \beta_l=1.4^{l-L} \ (l=1, \dots, L, \ L=49)$} \\ \hline
\end{tabular}
\end{table}

\begin{table}[htbp]
\caption{REMC settings for Bayesian hierarchical modeling.}
\label{tab:remc_settings_hie}
\centering
\begin{tabular}{lc}
\hline
Setting & Value \\ \hline
Number of iterations & 100,000 \\
Number of burn-in iterations & 25,000 \\
Number of replicas & 100 \\
Inverse temperature $\beta_l$ & $\beta_0=0, \beta_l=1.2^{l-L} \ (l=1, \dots, L, \ L=99)$ \\ \hline
\end{tabular}
\end{table}

\subsection{Physical parameter estimation}
\subsubsection{Cosine-band model}

\begin{figure}[t]
  \centering
  \includegraphics[width=0.75\linewidth]{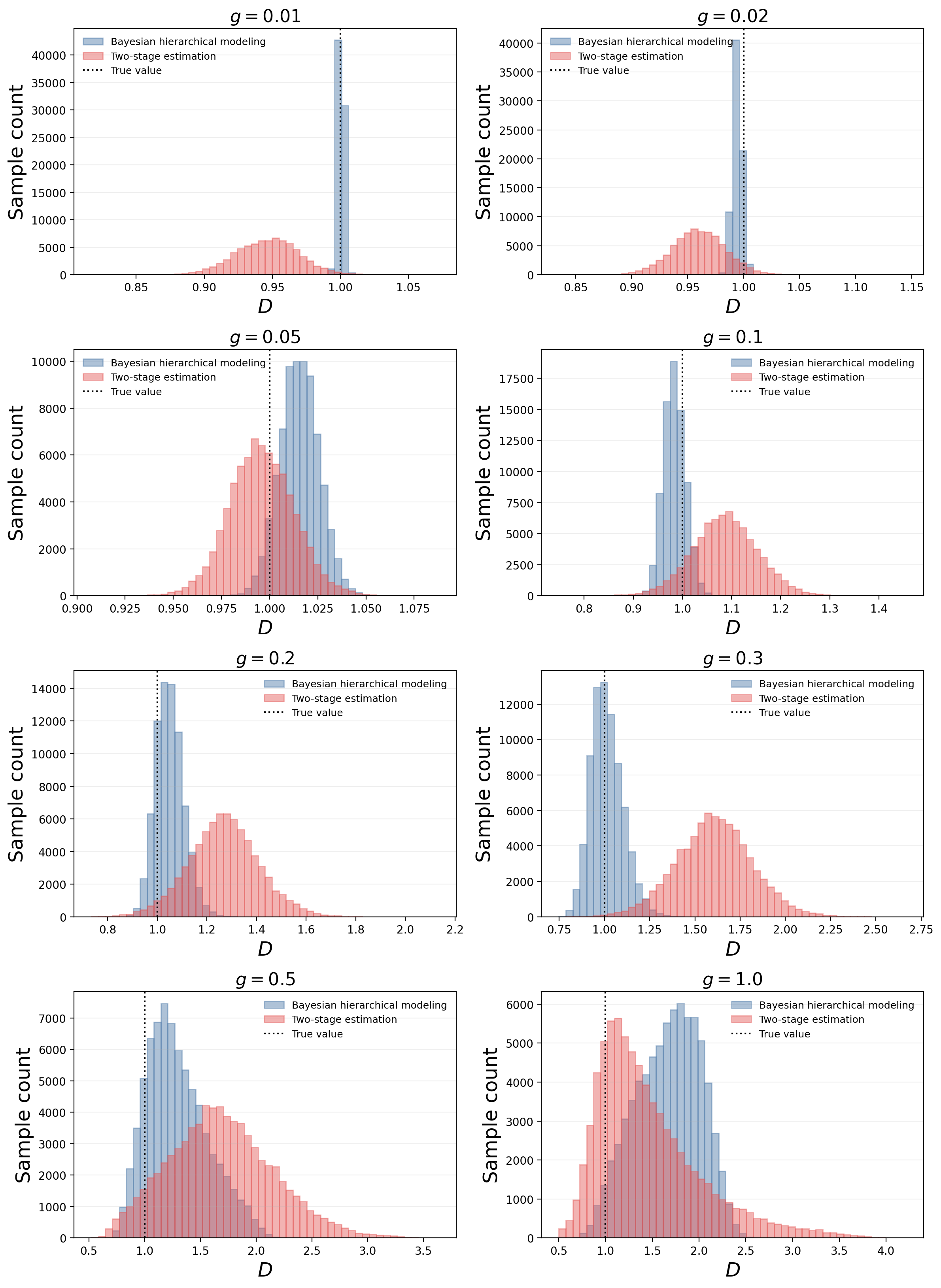}
  \caption{(Color online) Comparison of the posterior distributions of $D$ obtained by two-stage estimation and
  Bayesian hierarchical modeling.
  The red and blue histograms represent the posterior distributions obtained by two-stage estimation and
  Bayesian hierarchical modeling, respectively.
  The black dashed line indicates the true value.}
  \label{fig:posterior_D_cos}
\end{figure}

\begin{figure}[t]
  \centering
  \includegraphics[width=0.75\linewidth]{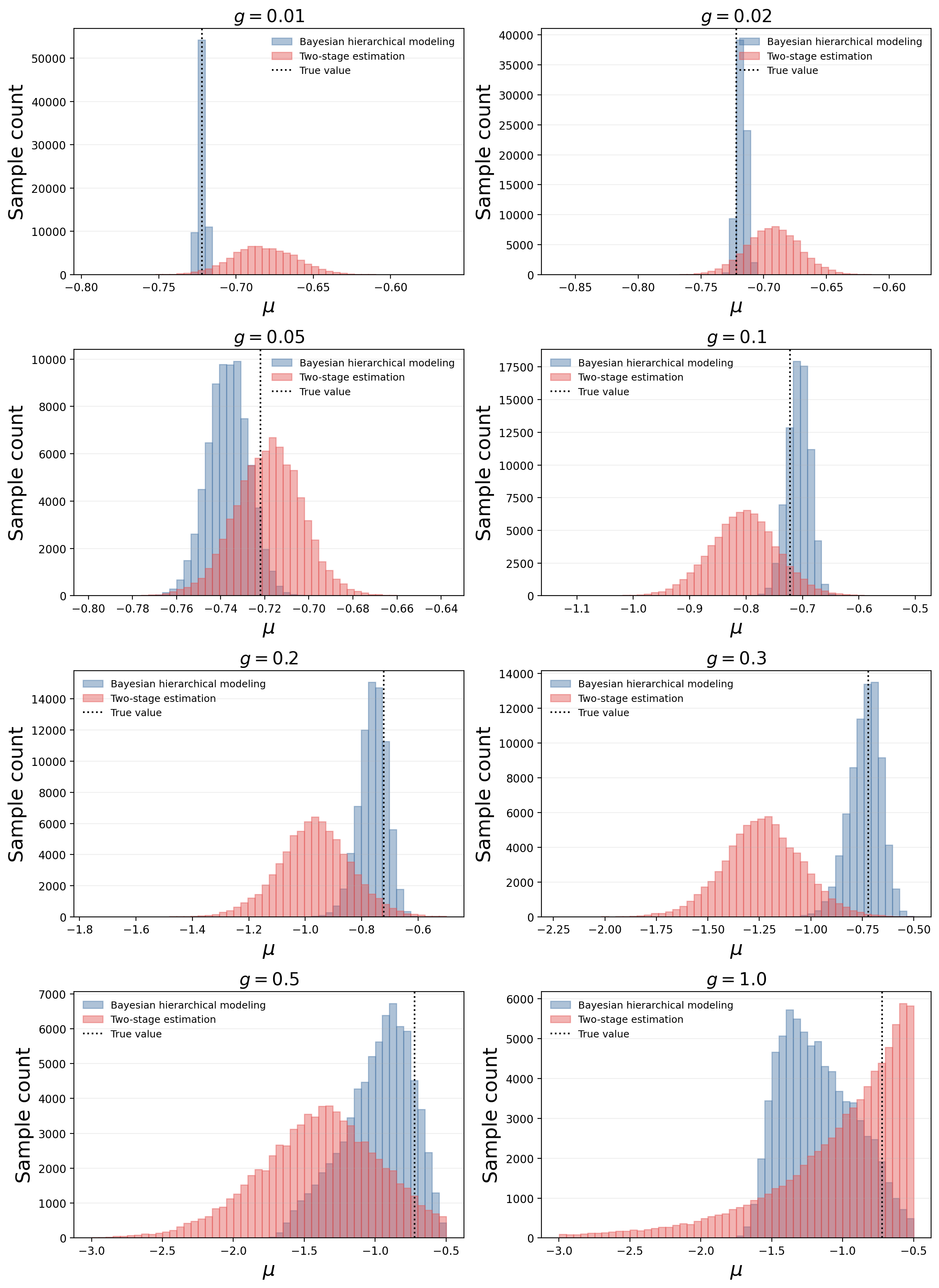}
  \caption{(Color online) Comparison of the posterior distributions of $\mu$ obtained by two-stage
  estimation and Bayesian hierarchical modeling.
  The red and blue histograms represent the posterior distributions obtained by two-stage estimation and
  Bayesian hierarchical modeling, respectively.
  The black dashed line indicates the true value.}
  \label{fig:posterior_mu_cos}
\end{figure}

The posterior distributions obtained by two-stage estimation and Bayesian hierarchical modeling are compared in
Figs.~\ref{fig:posterior_D_cos} and \ref{fig:posterior_mu_cos}, respectively.\par

As shown in Figs.~\ref{fig:posterior_D_cos} and \ref{fig:posterior_mu_cos}, for $g=0.01,0.02,0.05,0.1,0.2,0.3$, the posterior distributions 
of $D$ and $\mu$ obtained by Bayesian hierarchical modeling generally peak near the true values and are narrower than those obtained by two-stage estimation.
At $g=0.5$ and $1.0$, the posterior distributions obtained with both methods become broader, and their peaks deviate
further from the respective true values than those obtained for smaller $g$.
Nevertheless, Bayesian hierarchical modeling continues to yield narrower posterior distributions than two-stage
estimation even at these $g$.\par
The broadening of the posterior distributions is less pronounced than that observed for the PAM.
This difference is likely attributable to the simpler, single-band structure of the cosine-band model.
Table~\ref{tab:cos-band-map-std} lists the maximum a posteriori (MAP) estimates and posterior standard deviations
for each $g$.

\begin{table}[htbp]
 \centering
\caption{Comparison of the histogram-based MAP estimates and posterior standard deviations (SDs) for the cosine-band
parameters obtained by two-stage estimation and Bayesian hierarchical modeling for each $g$.
The true values are shown in parentheses in the column headings.}
 \begin{tabular}{llcccc}
 \toprule
 \hline
 Method & $g$ & \multicolumn{2}{c}{$D$ (true $=1.000$)}
 & \multicolumn{2}{c}{$\mu$ (true $=-0.722$)} \\
 \cmidrule(lr){3-4}\cmidrule(lr){5-6}
 & & MAP & SD & MAP & SD \\
 \hline\hline
 Two-stage estimation & \multirow{2}{*}{$0.01$} & $0.9523$ & $0.0235$ & $-0.6856$ & $0.0211$ \\
 Bayesian hierarchical modeling & & $1.0004$ & $0.0022$ & $-0.7220$ & $0.0021$ \\
 \hline
 Two-stage estimation & \multirow{2}{*}{$0.02$} & $0.9560$ & $0.0241$ & $-0.6907$ & $0.0216$ \\
 Bayesian hierarchical modeling & & $0.9953$ & $0.0041$ & $-0.7186$ & $0.0037$ \\
 \hline
 Two-stage estimation & \multirow{2}{*}{$0.05$} & $0.9922$ & $0.0169$ & $-0.7165$ & $0.0152$ \\
 Bayesian hierarchical modeling & & $1.0119$ & $0.0102$ & $-0.7336$ & $0.0093$ \\
 \hline
 Two-stage estimation & \multirow{2}{*}{$0.1$} & $1.0949$ & $0.0676$ & $-0.7984$ & $0.0607$ \\
 Bayesian hierarchical modeling & & $0.9836$ & $0.0220$ & $-0.7048$ & $0.0197$ \\
 \hline
 Two-stage estimation & \multirow{2}{*}{$0.2$} & $1.2524$ & $0.1429$ & $-0.9655$ & $0.1282$ \\
 Bayesian hierarchical modeling & & $1.0365$ & $0.0564$ & $-0.7524$ & $0.0488$ \\
 \hline
 Two-stage estimation & \multirow{2}{*}{$0.3$} & $1.5755$ & $0.2128$ & $-1.2070$ & $0.1910$ \\
 Bayesian hierarchical modeling & & $0.9758$ & $0.0881$ & $-0.7076$ & $0.0777$ \\
 \hline
 Two-stage estimation & \multirow{2}{*}{$0.5$} & $1.5505$ & $0.4698$ & $-1.3245$ & $0.4212$ \\
 Bayesian hierarchical modeling & & $1.1516$ & $0.2732$ & $-0.8725$ & $0.2422$ \\
 \hline
 Two-stage estimation & \multirow{2}{*}{$1.0$} & $1.1324$ & $0.5601$ & $-0.5750$ & $0.4827$ \\
 Bayesian hierarchical modeling & & $1.7395$ & $0.3452$ & $-1.3734$ & $0.2608$ \\
 \hline
 \end{tabular}
 \label{tab:cos-band-map-std}
\end{table}

\FloatBarrier
\subsubsection{Periodic Anderson model}

\begin{figure}[t]
  \centering
  \includegraphics[width=0.75\linewidth]{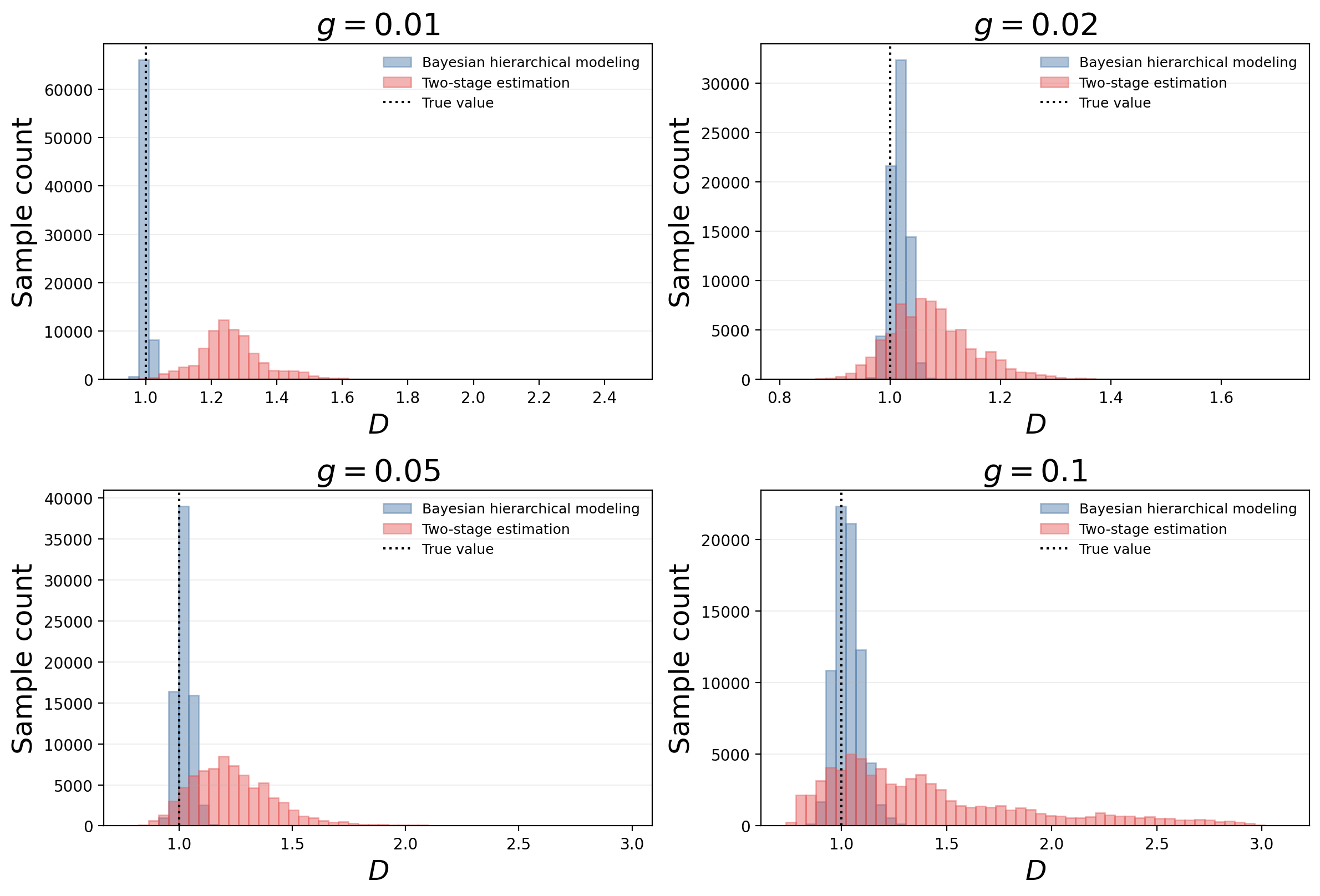}
  \caption{(Color online) Comparison of the posterior distributions of $D$ obtained by two-stage estimation and
  Bayesian hierarchical modeling.
  The red and blue histograms represent the posterior distributions obtained by two-stage estimation and
  Bayesian hierarchical modeling, respectively.
  The black dashed line indicates the true value.}
  \label{fig:posterior_D_PAM}
\end{figure}

\begin{figure}[t]
  \centering
  \includegraphics[width=0.75\linewidth]{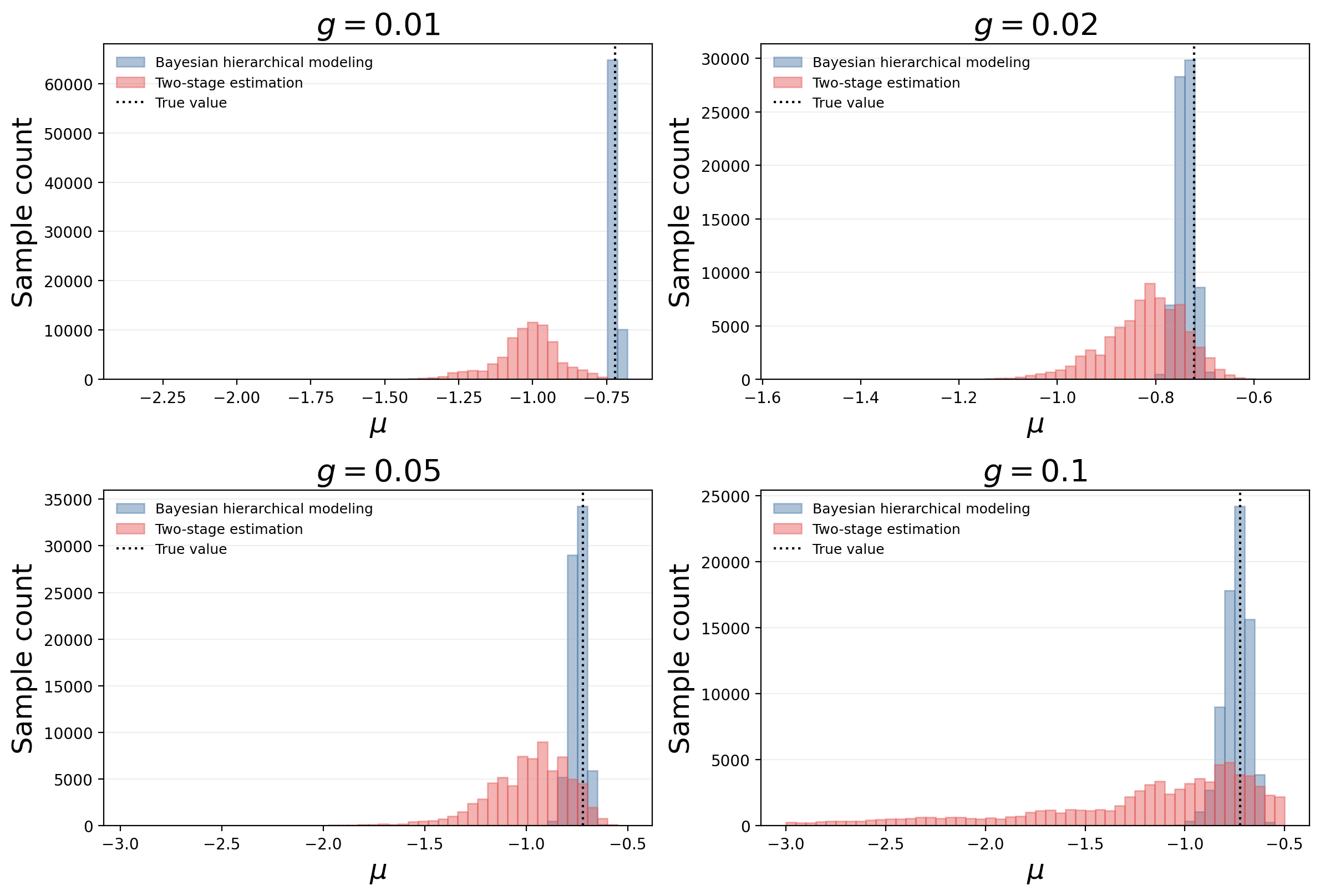}
  \caption{(Color online) Comparison of the posterior distributions of $\mu$ obtained by two-stage
  estimation and Bayesian hierarchical modeling.
  The red and blue histograms represent the posterior distributions obtained by two-stage estimation and
  Bayesian hierarchical modeling, respectively.
  The black dashed line indicates the true value.}
  \label{fig:posterior_mu_PAM}
\end{figure}

\begin{figure}[t]
  \centering
  \includegraphics[width=0.75\linewidth]{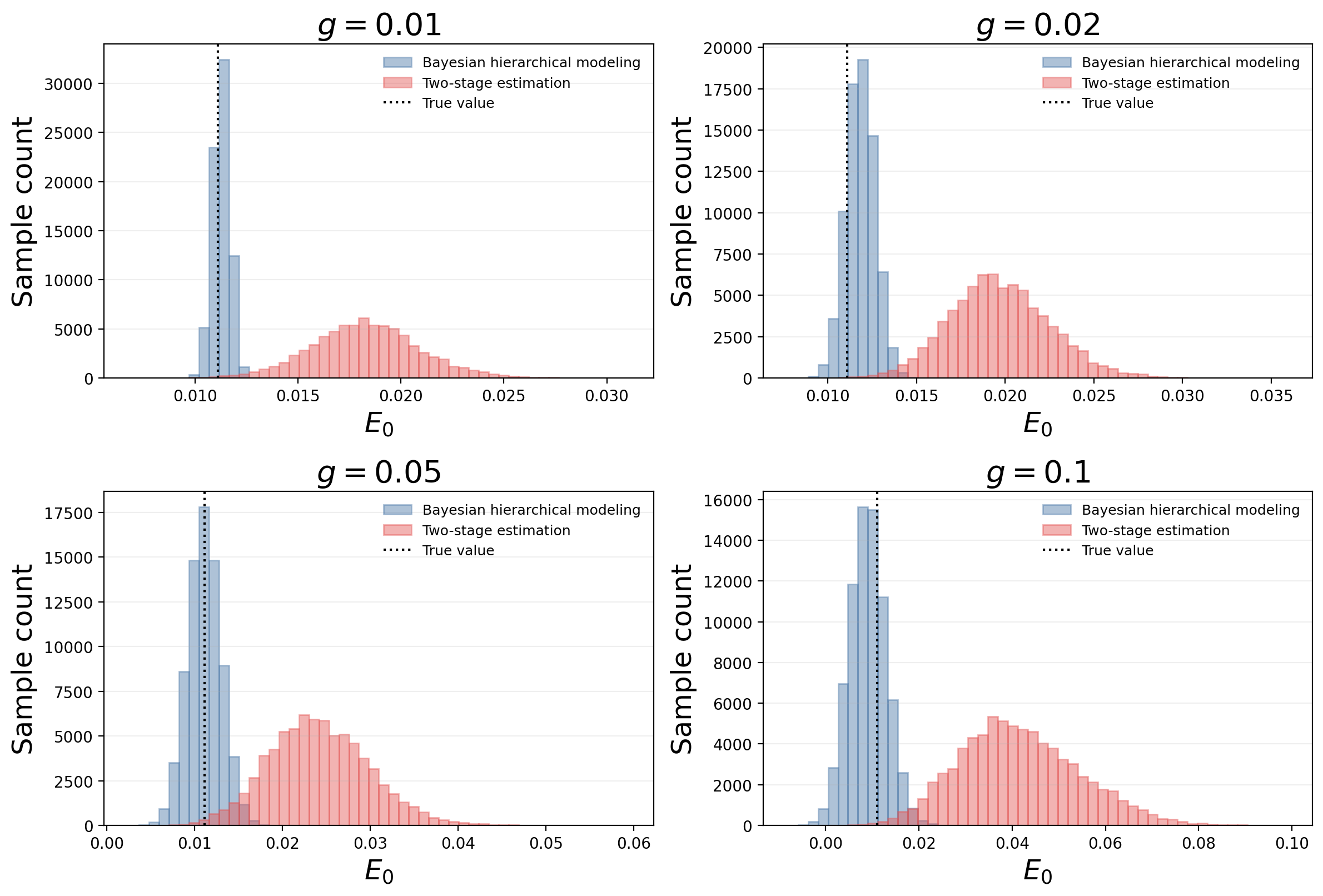}
  \caption{(Color online) Comparison of the posterior distributions of $E_0$ obtained by
  two-stage estimation and Bayesian hierarchical modeling.
  The red and blue histograms represent the posterior distributions obtained by two-stage estimation and
  Bayesian hierarchical modeling, respectively.
  The black dashed line indicates the true value.}
  \label{fig:posterior_E0_PAM}
\end{figure}

\begin{figure}[t]
  \centering
  \begin{minipage}[t]{0.44\textwidth}
    \centering
    \includegraphics[width=\linewidth]{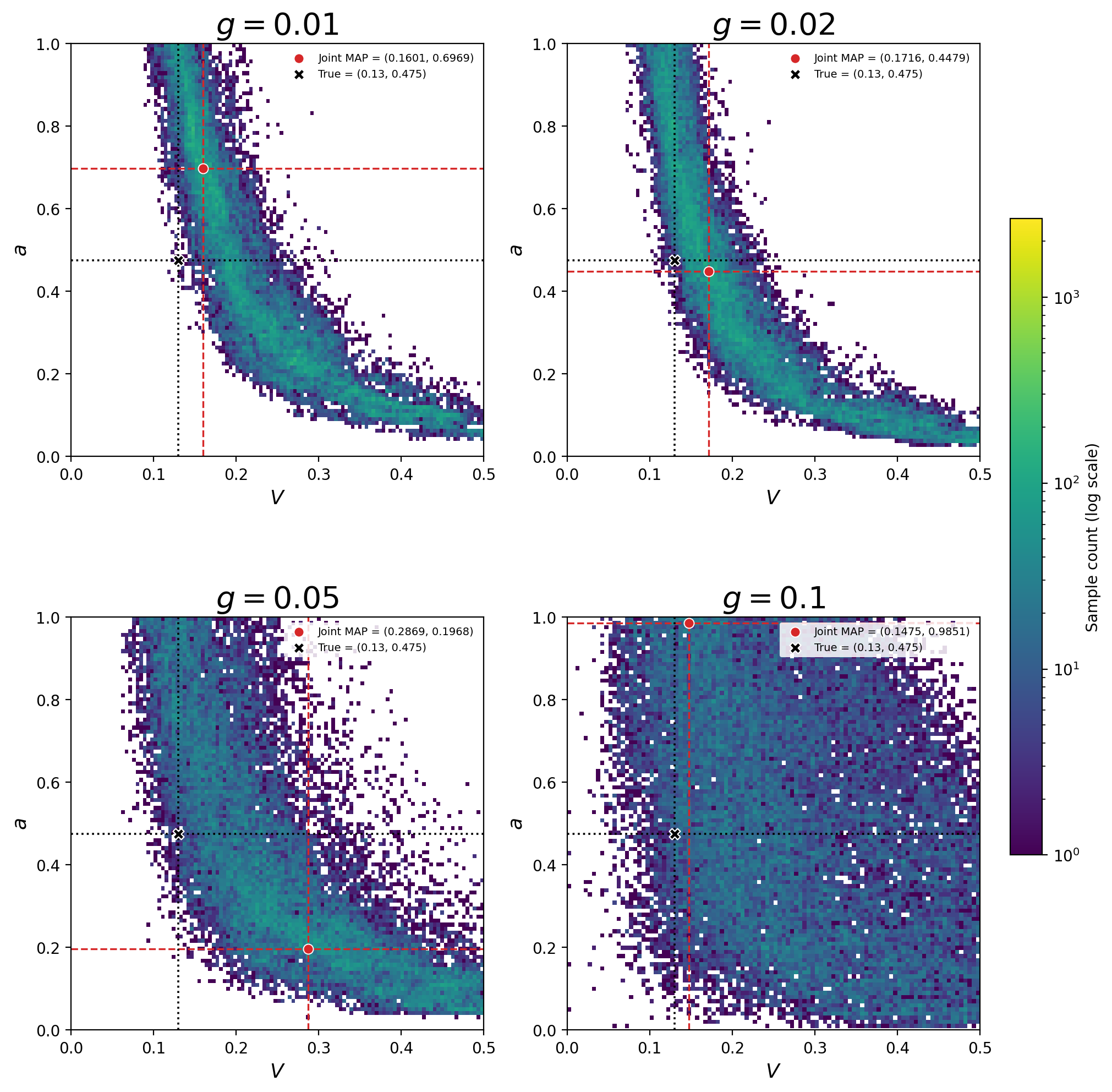}
    \par\small (a) Two-stage estimation
  \end{minipage}\hfill
  \begin{minipage}[t]{0.44\textwidth}
    \centering
    \includegraphics[width=\linewidth]{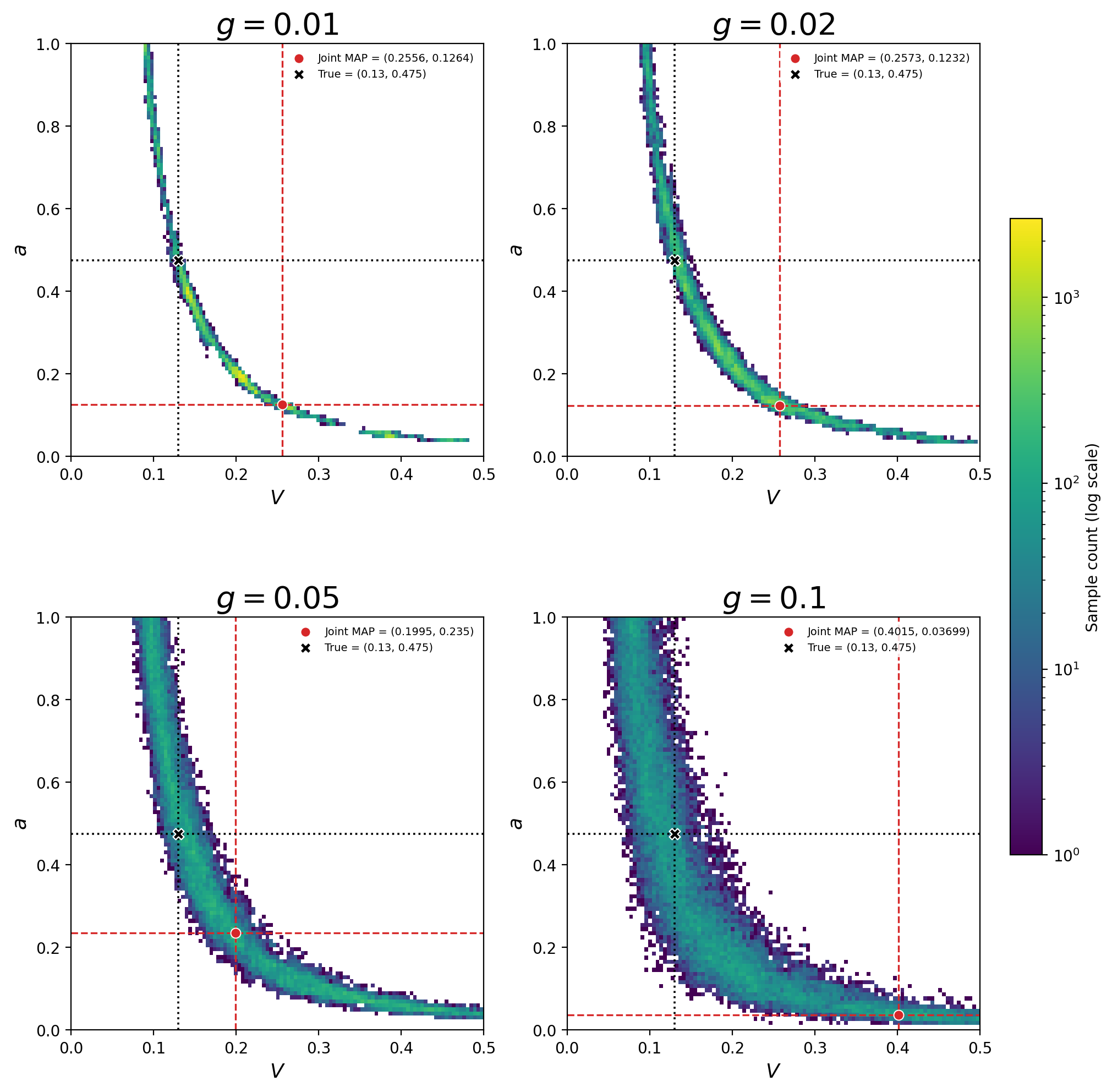}
    \par\small (b) Bayesian hierarchical modeling
  \end{minipage}
  \caption{(Color online) Comparison of the joint posterior distributions of $a$ and $V$.
  Panels (a) and (b) show the results obtained by two-stage estimation and Bayesian hierarchical modeling,
  respectively.}
  \label{fig:comp_av_post}
\end{figure}

\begin{figure}[t]
  \centering
  \includegraphics[width=0.75\linewidth]{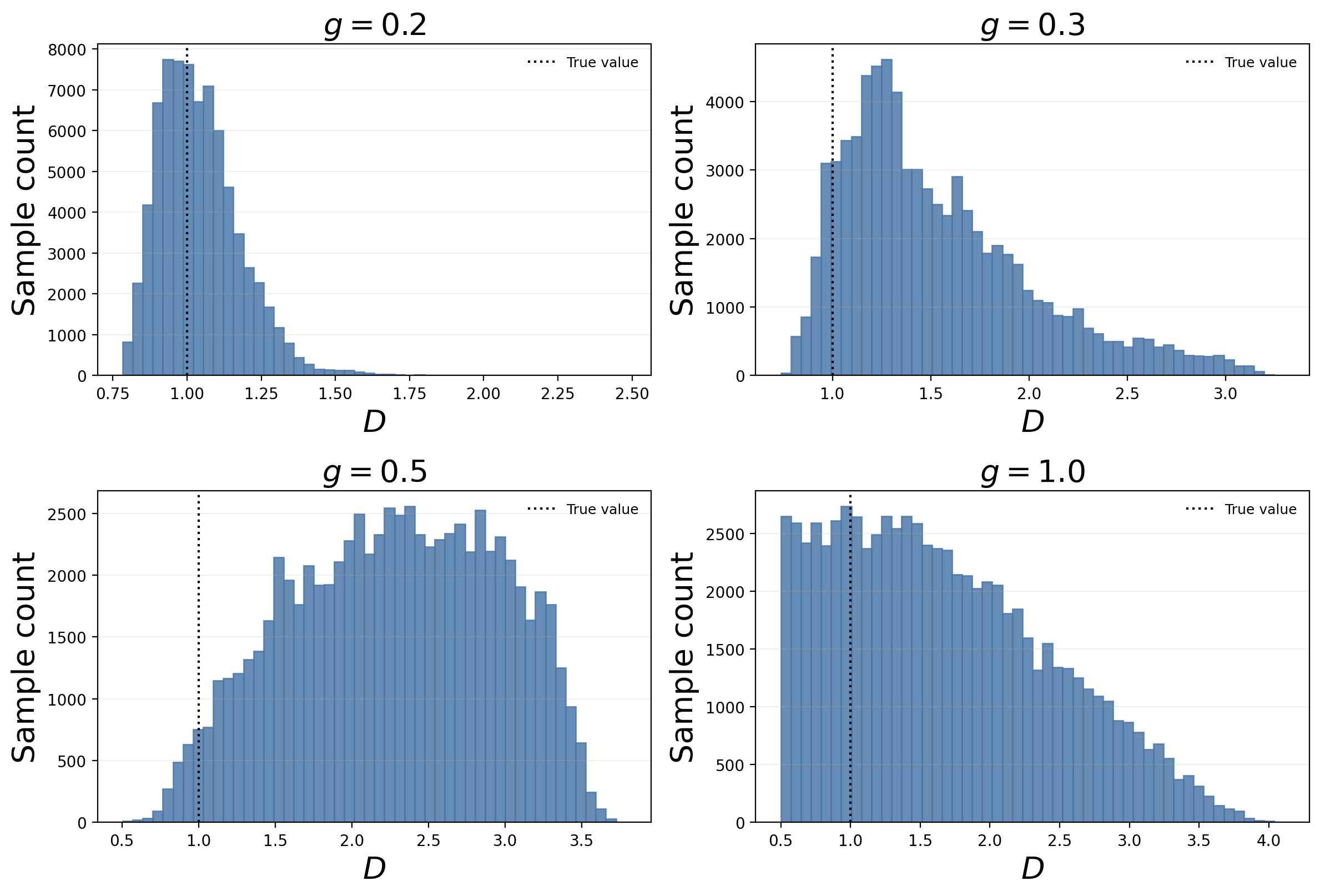}
  \caption{(Color online) Posterior distributions of $D$ obtained by Bayesian hierarchical modeling.
  The black dashed line indicates the true value.}
  \label{fig:posterior_D_PAM_large_g}
\end{figure}

\begin{figure}[t]
  \centering
  \includegraphics[width=0.75\linewidth]{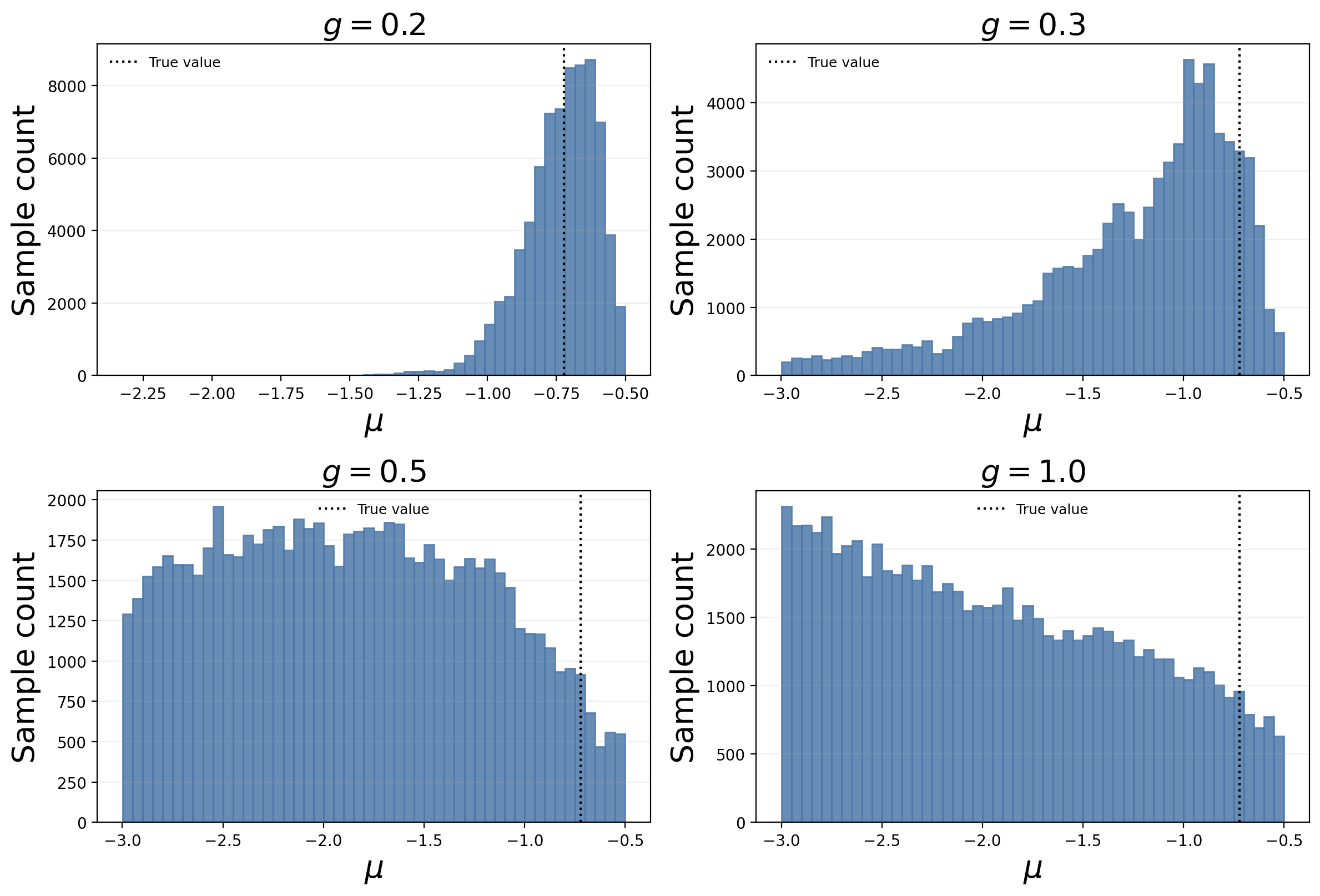}
  \caption{(Color online) Posterior distributions of $\mu$ obtained by Bayesian hierarchical modeling.
  The black dashed line indicates the true value.}
  \label{fig:posterior_mu_PAM_large_g}
\end{figure}

\begin{figure}[t]
  \centering
  \includegraphics[width=0.75\linewidth]{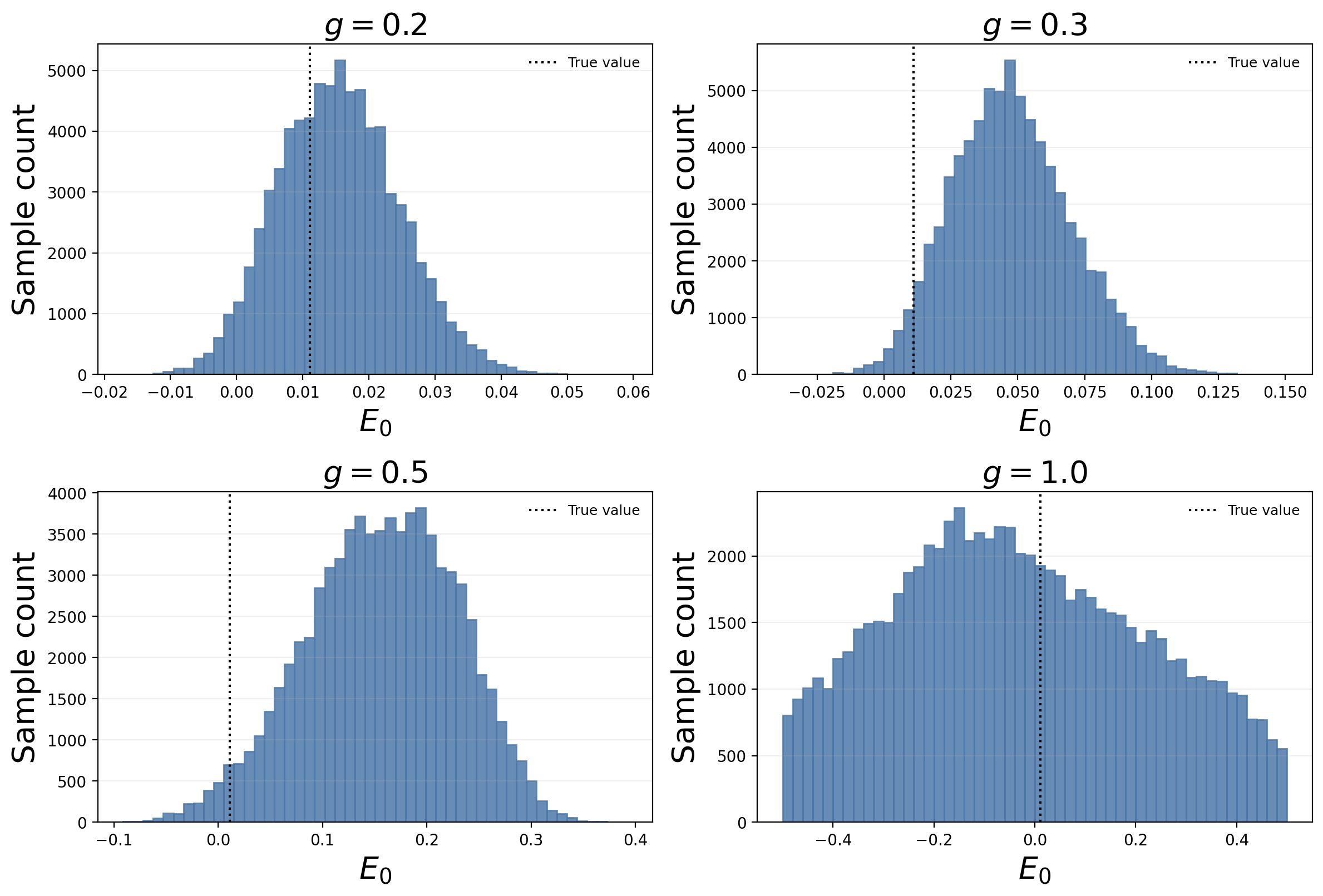}
  \caption{(Color online) Posterior distributions of $E_0$ obtained by Bayesian hierarchical
  modeling.
  The black dashed line indicates the true value.}
  \label{fig:posterior_E0_PAM_large_g}
\end{figure}

\begin{figure}[t]
  \centering
  \includegraphics[width=0.75\linewidth]{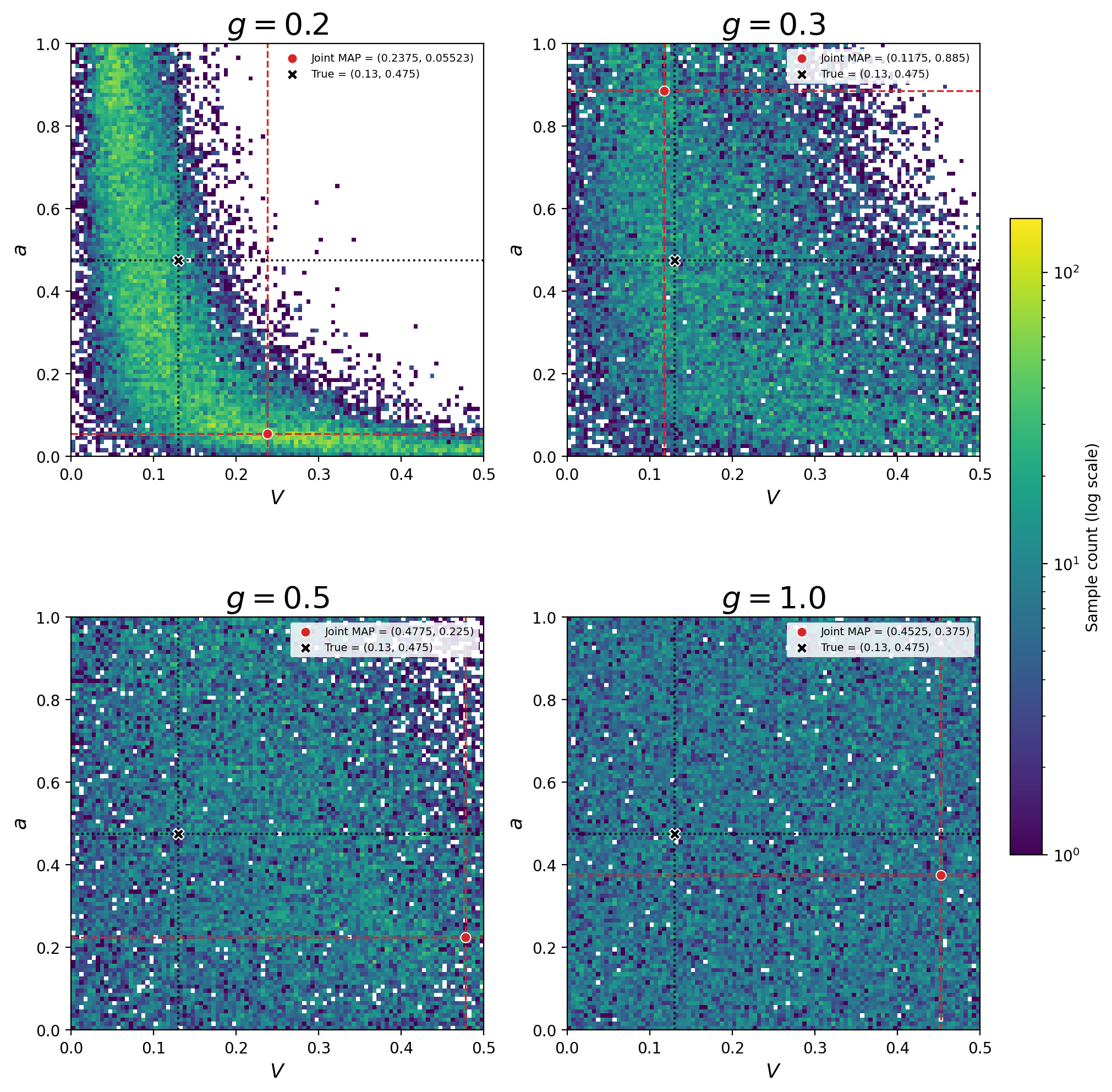}
  \caption{(Color online) Joint posterior distributions of $a$ and $V$
  obtained by Bayesian hierarchical modeling.}
  \label{fig:posterior_a_V_PAM_large_g}
\end{figure}

Figures~\ref{fig:posterior_D_PAM}, \ref{fig:posterior_mu_PAM}, \ref{fig:posterior_E0_PAM}, and
\ref{fig:comp_av_post} compare the posterior distributions of the band-dispersion parameters obtained by two-stage
estimation and Bayesian hierarchical modeling.
Figures~\ref{fig:posterior_D_PAM}, \ref{fig:posterior_mu_PAM}, and \ref{fig:posterior_E0_PAM} show the posterior
distributions of $D$, $\mu$, and $E_0$, respectively.
For all three parameters, the posterior distributions obtained by Bayesian hierarchical modeling peak near the true
values and are narrower than those obtained by two-stage estimation.
Figure~\ref{fig:comp_av_post} shows the joint posterior distributions of $a$ and $V$.
Because $a$ and $V$ enter the PAM band dispersion through the combination $aV^2$, their joint posterior distributions
exhibit a correlation.
The posterior distributions broaden as $g$ increases.
For two-stage estimation, the joint posterior distribution at $g=0.1$ differs markedly from those obtained at smaller
$g$ and becomes broadly dispersed.
In contrast, the joint posterior distribution obtained by Bayesian hierarchical modeling retains its correlation
structure even at $g=0.1$.\par

Because the joint posterior distribution obtained by two-stage estimation becomes broadly dispersed and loses its
correlation structure at $g=0.1$, whereas that obtained by Bayesian hierarchical modeling retains this structure,
we further examined the posterior distributions obtained by Bayesian hierarchical modeling at larger $g$
to explore the practical limits of reliable parameter estimation.
The posterior distributions for $g=0.2,0.3,0.5,1.0$ are shown in
Figs.~\ref{fig:posterior_D_PAM_large_g}, \ref{fig:posterior_mu_PAM_large_g},
\ref{fig:posterior_E0_PAM_large_g}, and \ref{fig:posterior_a_V_PAM_large_g}.
The posterior distributions of $D$ and $E_0$ retain peaks,
whereas that of $\mu$ becomes nearly uniform at $g=0.5$.
The correlation structure between $a$ and $V$ becomes less pronounced at $g=0.3$, and their joint posterior
distributions become nearly uniform at $g=0.5$ and $g=1.0$.
Table~\ref{tab:pam-map-std} lists the MAP estimates and posterior standard deviations for each value of $g$.

\begin{table}[htbp]
 \centering
\caption{Comparison of the histogram-based MAP estimates and posterior SDs for the PAM parameters
obtained by two-stage estimation and Bayesian hierarchical modeling for each $g$.
The true values are shown in parentheses in the column headings.}
 \setlength{\tabcolsep}{2.5pt}
 \begin{tabular}{llcccccc}
 \toprule
 \hline
 Method & $g$ & \multicolumn{2}{c}{\shortstack{$D$\\(true $=1.000$)}}
 & \multicolumn{2}{c}{\shortstack{$\mu$\\(true $=-0.722$)}}
 & \multicolumn{2}{c}{\shortstack{$E_0$\\(true $=0.0111$)}} \\
 \cmidrule(lr){3-4}\cmidrule(lr){5-6}\cmidrule(lr){7-8}
 & & MAP & SD & MAP & SD & MAP & SD \\
 \hline\hline
 Two-stage estimation & \multirow{2}{*}{$0.01$} & $1.2377$ & $0.1012$ & $-1.0003$ & $0.1118$ & $0.0182$ & $0.0027$ \\
 Bayesian hierarchical modeling & & $0.9970$ & $0.0075$ & $-0.7187$ & $0.0080$ & $0.0113$ & $0.0004$ \\
 \hline
 Two-stage estimation & \multirow{2}{*}{$0.02$} & $1.0557$ & $0.0765$ & $-0.8116$ & $0.0843$ & $0.0193$ & $0.0028$ \\
 Bayesian hierarchical modeling & & $1.0122$ & $0.0155$ & $-0.7356$ & $0.0167$ & $0.0119$ & $0.0008$ \\
 \hline
 Two-stage estimation & \multirow{2}{*}{$0.05$} & $1.1962$ & $0.1993$ & $-0.9201$ & $0.2231$ & $0.0224$ & $0.0057$ \\
 Bayesian hierarchical modeling & & $1.0290$ & $0.0325$ & $-0.7502$ & $0.0352$ & $0.0109$ & $0.0019$ \\
 \hline
 Two-stage estimation & \multirow{2}{*}{$0.1$} & $1.0438$ & $0.4958$ & $-0.7752$ & $0.5711$ & $0.0365$ & $0.0128$ \\
 Bayesian hierarchical modeling & & $1.0137$ & $0.0617$ & $-0.7207$ & $0.0649$ & $0.0089$ & $0.0040$ \\
 \hline
 Bayesian hierarchical modeling & $0.2$ & $0.9354$ & $0.1362$ & $-0.6283$ & $0.1364$ & $0.0156$ & $0.0091$ \\
 \hline
 Bayesian hierarchical modeling & $0.3$ & $1.2752$ & $0.4844$ & $-0.9749$ & $0.5252$ & $0.0469$ & $0.0222$ \\
 \hline
 Bayesian hierarchical modeling & $0.5$ & $2.3762$ & $0.6730$ & $-2.5245$ & $0.6510$ & $0.1940$ & $0.0718$ \\
 \hline
 Bayesian hierarchical modeling & $1.0$ & $0.9693$ & $0.7696$ & $-2.9750$ & $0.6917$ & $-0.1500$ & $0.2477$ \\
 \hline
 \end{tabular}
 \label{tab:pam-map-std}
\end{table}

%% file: sections/discussion_conclusion.tex

\section{Discussion and Conclusions}
\label{sec:discussion_conclusion}
We discuss the results of the numerical experiments presented in
Sect.~\ref{sec:numerical_experiments} and summarize the conclusions of this study.
In Sect.~\ref{sec:numerical_experiments}, we compared the posterior distributions of the band-dispersion
parameters obtained by two-stage estimation and Bayesian hierarchical modeling for synthetic ARPES data generated
using a cosine-band model and the PAM.\par

For the cosine-band model, Figs.~\ref{fig:posterior_D_cos} and \ref{fig:posterior_mu_cos} show that, at relatively
small values of $g$, the posterior distributions of $D$ and $\mu$ obtained by Bayesian
hierarchical modeling are concentrated around the true values and narrower than those obtained by two-stage
estimation.
As $g$ increases, the posterior distributions obtained with both methods become broader, and their peaks deviate
further from the respective true values.
Nevertheless, Bayesian hierarchical modeling continues to yield narrower posterior distributions than two-stage
estimation under most conditions.\par

The PAM results indicate similar trends.
As shown in Figs.~\ref{fig:posterior_D_PAM}, \ref{fig:posterior_mu_PAM}, and
\ref{fig:posterior_E0_PAM}, the posterior distributions of $D$, $\mu$, and $E_0$ obtained by Bayesian hierarchical
modeling peak near the true values and are narrower than those obtained by two-stage estimation.
The joint posterior distributions of $a$ and $V$ shown in Fig.~\ref{fig:comp_av_post} exhibit a strong correlation
because these parameters enter the band-dispersion model through the combination $aV^2$.
This correlation structure does not indicate that $a$ and $V$ can each be determined independently with high precision;
rather, it indicates that the data primarily constrain their combination.
At $g=0.1$, the joint posterior distribution obtained by two-stage estimation becomes broadly dispersed and loses
its correlation structure, whereas that obtained by Bayesian hierarchical modeling retains this structure.
This result suggests that Bayesian hierarchical modeling retains more of the spectral information relevant to the
band dispersion even when the spectral peaks are broadened.\par

Figures~\ref{fig:posterior_D_PAM_large_g}, \ref{fig:posterior_mu_PAM_large_g},
\ref{fig:posterior_E0_PAM_large_g}, and \ref{fig:posterior_a_V_PAM_large_g}, however, show that the parameter-estimation
performance of Bayesian hierarchical modeling also decreases as $g$ increases.
The posterior distributions of $D$ and $E_0$ retain peaks at relatively large $g$, whereas the
posterior distribution of $\mu$ becomes nearly uniform at $g=0.5$.
The correlation structure between $a$ and $V$ becomes less pronounced at $g=0.3$, and their joint posterior
distributions become nearly uniform at $g=0.5$ and $g=1.0$.
Thus, the $g$ at which reliable estimation becomes difficult depends on the parameter.
Compared with two-stage estimation, Bayesian hierarchical modeling retains informative posterior structures at
larger $g$, although the practical limit depends on the parameter.\par

In two-stage estimation, each EDC extracted from the two-dimensional photoelectron-count dataset is analyzed independently, and
the estimated peak positions are used as input to the second stage.
In this process, the information contained in the shape of each EDC is reduced to an estimated peak position, and
the uncertainty in the first-stage estimates is not directly propagated to the second stage.
By contrast, Bayesian hierarchical modeling integrates the spectral-intensity and band-dispersion models into a
single probabilistic model and simultaneously estimates all parameters using the likelihood of the complete set of
counts $\{I_{ij}\}$.
The consistent use of information along both the wave-number and energy directions likely accounts for posterior
distributions that are narrower and more concentrated around the true values and for the retention of the correlation
structure up to larger $g$. However, the model used in this study does not include momentum dependence of $V$. 
When analyzing real data, an extension in which $V$ is treated as a momentum-dependent function
$V(k)$ may be considered.\tempcite{danzenbacher_momentum_2007}
\par
In summary, for synthetic ARPES data generated using the cosine-band model and PAM, Bayesian hierarchical
modeling yielded posterior distributions of the band-dispersion parameters that were more tightly concentrated
around the true values than those obtained by two-stage estimation under most conditions.
For the PAM, Bayesian hierarchical modeling retained the correlation structure between $a$ and $V$ even at
$g=0.1$, whereas two-stage estimation did not.
At still larger $g$, however, reliable parameter estimation eventually became difficult
even with Bayesian hierarchical modeling, and the corresponding limit differed among the parameters.
Point estimates alone, including those obtained by least-squares fitting, do not represent parameter uncertainties
or correlations between parameters as probability distributions.
Bayesian measurement, by contrast, characterizes these quantities through the joint posterior distribution,
enabling both quantitative and qualitative assessment of the loss of estimation reliability examined in this study.
\tempcite{nagata_bayesian_2019,katakami_bayesian_2022}
Applications of this framework to more complex band structures, including superconducting gaps and kink
structures, are promising future directions.